\documentclass{aa}  
\usepackage{amsmath}
\usepackage{graphicx}
\usepackage{hyperref}
\usepackage{color}
\usepackage[dvipsnames]{xcolor}
\usepackage{txfonts}
\usepackage{multirow}
\usepackage{multicol}
\usepackage{booktabs}
\usepackage{longtable}
\usepackage{lineno}
\usepackage[normalem]{ulem}
\usepackage[normalem]{ulem}
\usepackage{cancel}

\usepackage{siunitx}
\usepackage{color}

\newcommand{\kms}{{\rm km\,s^{-1}}}
\newcommand{\ms}{{\rm m\,s^{-1}}}
\newcommand{\cms}{{\rm cm\,s^{-1}}}
\newcommand{\lya}{Lyman-$\alpha$ }

\begin{document} 

   \title{The ESPRESSO Redshift Drift Experiment}
   
   \subtitle{II. High-Fidelity Template of QSO J212540.96-171951.32's Lyman-$\alpha$ forest}

   \author{
          C. M. J. Marques \inst{1,2,3}\thanks{Catarina.Marques@astro.up.pt},
          A. Trost\inst{4,5,6},
          G. Cupani\inst{4,7},
          S. Cristiani\inst{4,6,7},
          C. J. A. P. Martins\inst{1,2},
          T. Azevedo Silva\inst{8},
          V. D'Odorico\inst{4,7},
          D. Milakovi{\'c}\inst{4,7},
          M. T. Murphy\inst{9},
          L. Pasquini\inst{8},
          K. Boutsia\inst{10},
          P. A. C. Cunha\inst{1,2,3,11},
          A. Grazian\inst{12},
          J. I. Gonz\'alez Hern\'andez\inst{13,14},
          N. J. Nunes\inst{15},
          F. Pepe\inst{16},
          M. Porru\inst{4}.
          N. C. Santos\inst{2,3},
          A. Sozzetti\inst{17},
          A. Su\'arez Mascare\~no\inst{13,14}
          }
    \institute{
    Centro de Astrofísica da Universidade do Porto, Rua das Estrelas, 4150-762 Porto, Portugal
    \and
    Instituto de Astrofísica e Ciências do Espaço, Universidade do Porto, Rua das Estrelas, 4150-762 Porto, Portugal
    \and
    Faculdade de Ciências, Universidade do Porto, Rua do Campo Alegre, 4150-007 Porto, Portugal
    \and
    INAF -- Osservatorio Astronomico di Trieste, Via G.B. Tiepolo, 11, I-34143 Trieste, Italy
    \and 
    Dipartimento di Fisica dell’Università di Trieste, Sezione di Astronomia, Via G.B. Tiepolo, 11, I-34143 Trieste, Italy
    \and
    INFN -- National Institute for Nuclear Physics, via Valerio 2, I-34127 Trieste
    \and
    IFPU -- Institute for Fundamental Physics of the Universe, via Beirut 2, I-34151 Trieste, Italy
    \and
    INAF -- Osservatorio Astrofisico di Arcetri, Via E. Fermi 5, I-50100, Firenze, Italy
    \and
    Centre for Astrophysics and Supercomputing, Swinburne University of Technology, Hawthorn, Victoria 3122, Australia
    \and
    Cerro Tololo Inter-American Observatory/NSF NOIRLab, Casilla 603, La Serena, Chile
    \and
    Dipartimento di Fisica e Astronomia "Augusto Righi" - Alma Mater Studiorum Universit\`a di Bologna, via Piero Gobetti 93/2, 40129 Bologna, Italy
    \and
    INAF -- Osservatorio Astronomico di Padova, Vicolo dell'Osservatorio 5, I-35122, Padova, Italy
    \and
    Instituto de Astrof{\'\i}sica de Canarias, E-38205 La Laguna, Tenerife, Spain
    \and
    Universidad de La Laguna, Dept. Astrof{\'\i}sica, E-38206 La Laguna, Tenerife, Spain
    \and
    Instituto de Astrof\'isica e Ciências do Espa\c{c}o, Faculdade de Ci\^encias da Universidade de Lisboa, Campo Grande, PT1749-016 Lisboa, Portugal
    \and
    Département d'astronomie de l'Université de Genève, Chemin Pegasi 51, 1290 Versoix, Switzerland
    \and
    INAF -- Osservatorio Astrofisico di Torino, Via Osservatorio 20, I-10025 Pino Torinese, Italy
    }

   \date{Received XXX; accepted YYY}

  \abstract
    {Standard cosmological probes map our current light cone, but measuring the redshift drift of objects following the cosmological flow allows a direct comparison of different past light cones. In this way, a measurement of redshift drift provides a direct probe of the expansion history of the Universe.}
    {Towards a future measurement of the redshift drift, we construct a high-fidelity template of the Lyman-$\alpha$ forest of bright quasar QSO J212540.96-171951.32 (SB1), based on its first observing epoch, and estimate the corresponding single-epoch velocity uncertainty. We derive analytical forecasts for the achievable precision in future two-epoch observations with SB1 and validate our analysis by re-analysing the two-epoch dataset of the independent quasar QSO J052915.80-435152.0 (SB2).}
    {We used $9$ hours of high-resolution ESPRESSO Guaranteed Time Observations (GTO) of SB1 to build a noise-suppressed spectral template of its Lyman-$\alpha$ forest, constructed using Monte Carlo realisations combined with an adapted Savitzky–Golay (SG) filter. The single-epoch velocity uncertainty of the first SB1 observation epoch was estimated via the $\chi^2$ statistic. The dependence of the velocity shift measurement uncertainty on the signal-to-noise ratio (S/N) of a hypothetical second epoch was derived analytically. Additionally, a re-analysis of SB2 was carried out using our SG method combined with the $\chi^2$ statistic to measure the velocity shift between epochs.}
    {For SB1, we obtain a single-epoch velocity uncertainty of $\sigma_{SE} =7.64~\mathrm{m ~s^{-1}}$ from a single epoch at a median S/N$\sim49$.
    This result, combined with the photon-noise scaling relationship $\sigma_{SE} \propto \mathrm{S/N}^{-1}$, allows us to forecast the achievable precision for any future two-epoch combination with SB1.
    The application of our method to the re-analysis of SB2 yields a velocity shift measurement $\Delta v = (-0.60 \pm7.24)~\mathrm{m ~s^{-1}}$, consistent with previous measurements and with zero velocity shift within the uncertainties.}
    {Our analysis confirms the applicability of the SG filter-based template method and demonstrates a single-epoch velocity sensitivity below $10~\mathrm{m ~s^{-1}}$, providing the basis for future multi-epoch constraints on the redshift drift. The consistent application of the method to two independent quasars supports its use in the continuing ESPRESSO Redshift Drift Experiment and in the development of the analysis framework required for future $\mathrm{cm ~s^{-1}}$-level redshift drift measurements.}

\titlerunning{The ESPRESSO Redshift Drift Experiment II}
\authorrunning{C.M.J. Marques et al.}

\maketitle
\nolinenumbers

\section{Introduction}

The possibility of a direct measurement of the expansion history of the universe was first envisaged by \citet{Sandage1962}, who pointed out that the redshift, $z$, of cosmologically distant sources experiences a small variation over time due to the evolution of the Universe's expansion rate. As explicitly shown by \citet{McVittie1962}, this change in the cosmological redshift  -- the redshift drift $\dot{z}$ -- can in the simplest case be expressed as
\begin{equation}
    \label{eq:sandage}
    \dot{z}=(1+z)H_0-H(z)\,,
\end{equation}
where $H$ is the Hubble parameter at redshift $z$, and $H_0$ is its present-day value. One can show that in a universe containing only standard fluids (e.g., radiation and matter), the redshift drift is negative at all redshifts. Conversely, a positive drift implies a violation of the strong energy condition and therefore the presence of dark energy \citep{Liske2008,Uzan2008,Quercellini2012,Heinesen2021}.

The redshift drift is conceptually simple and its measurement relies only on monitoring the redshift of several distant cosmological objects over a suitable experiment time, typically of the order of years.
The observational challenge stems from the fact that it is an extremely small signal, only a few $\mathrm{cm ~s^{-1}}$ per decade. As suggested by \citet{Loeb1998}, the series of absorption lines in the spectra of all quasars (QSOs) with $z< \sim 6$ resulting from the intergalactic medium (IGM) between the observer and the QSO itself -- the Lyman-$\alpha$ forest -- is the most suitable target for redshift drift measurements. 
Although photon-starved, the measurement is expected to be primarily limited by systematics, highlighting the importance of instrumental stability and positioning the redshift drift as a key science case for modern high-resolution spectroscopy.
Specifically, there are requirements for the precision and stability of astrophysical facilities capable of detecting the signal \citep{HIRES}. In the high-redshift regime ($2 \le z \le 4$, the matter era), the first detections of the redshift drift are foreseen to be carried out by the ArmazoNes High-Dispersion Echelle Spectrograph (ANDES) at ESO's Extremely Large Telescope (ELT) \citep{Marconi2024, Martins2024}. On the other hand, at lower redshift ($z \le 1$, the acceleration era), the full configuration of the Square Kilometre Array (SKA) should also be able to detect the signal through a different technique that does not rely on the \lya forest \citep{Klockner}.

Until recently, with the exception of \cite{Trost2025}, only upper limits on the redshift drift signal have been obtained, all relying on tracers other than the Lyman-$\alpha$ forest. In the radio domain, \citet{Darling2012} used H~\textsc{i} 21 cm absorption lines, while \citet{Cooke2020} analysed the differential acceleration of metal absorbers along the sightlines with respect to nearby \lya lines.
In both cases, the sensitivity achieved by these measurements is about three orders of magnitude worse than what is required to detect the expected redshift drift.
In preparation for the scientific exploitation of ANDES, the first dedicated Redshift Drift Experiment is currently underway.
The instrument chosen for this experiment is the Echelle SPectrograph for Rocky Exoplanets and Stable Spectroscopic Observations (ESPRESSO, \cite{Pepe}).
This spectrograph was selected not only because it is the direct predecessor of ANDES in terms of design and performance objectives, but also because it comes closest to meeting the the stringent requirements of long-term wavelength stability and high radial velocity accuracy, which are essential for detecting drifts in redshift.
ESPRESSO is therefore the best instrument for validating observation strategies and data analysis techniques ahead of ANDES.
The ESPRESSO Redshift Drift Experiment is being led by the ESPRESSO Science Team as part of the Guaranteed Time of Observations (GTO) and is based on ESPRESSO observations of two bright quasars.

The first results of the ESPRESSO Redshift Drift Experiment, based on two epochs of observations of the QSO J$052915.80$-$435152.0$ ($z_{em}=3.962$) or Super Bright 2 (SB2), were recently presented in \cite{Trost2025}, hereafter denoted Paper I, with an extension in Paper III \citep{TrostPaperIII}.
In the present work, we present a first exploration of the other quasar, QSO J$212540.96$-$171951.32$ or Super Bright 1 (SB1), relying on a single epoch of observations using ESPRESSO's high-resolution, high-stability spectroscopy.
Technical issues in the instrument calibration postponed the second observational epoch for SB1, but the first epoch alone provides a valuable opportunity to quantify the radial velocity sensitivity achievable with ESPRESSO in real data and to validate the analysis pipeline in preparation for multi-epoch comparisons.

Nine observations from this first epoch were combined to construct a high signal-to-noise ratio (S/N) spectral template, an empirical reference derived directly from the data.
Within this framework, we measure the single-epoch velocity uncertainty $\sigma_{SE}$, investigate its dependence on S/N of a hypothetical second epoch, and compare the results with analytical forecasts and with SB2 from Paper I. We further derive predictions for the uncertainty in future two-epoch observations and validate the method through internal consistency tests.
The structure of the paper is as follows. Sect.~\ref{sect:target} introduces the second quasar targeted in the ESPRESSO Redshift Drift Experiment. Sect.~\ref{sect:data} describes the observations and data reduction, including the identification of metallic lines and strong absorbers. Sect.~\ref{sect:model} and Sect.~\ref{sect:vel_unc} present the template construction and the analysis of the single-epoch velocity uncertainty. Sect.~\ref{sect:theo_pred} and Sect.~\ref{sect:SNfunction} outline the theoretical predictions and expected uncertainties for a second epoch, followed by internal consistency tests in Sect.~\ref{sect:consistency_test}. In Sect.~\ref{sect:SB2analysis}, we compare the analysis methods for the two QSOs and revisit SB2 using our approach. Finally, Sect.~\ref{sect:discussion} summarises the results.

\section{Target selection}\label{sect:target}

The ESPRESSO Redshift Drift Experiment relies on two QSOs of the Golden Sample of bright quasars selected in the QUBRICS survey \citep{QUBRICS2023}, chosen specifically for their brightness and suitability for precise measurements of the cosmological redshift drift.
Paper I presented a first analysis of the brightest object in the sample. Here, we focus on the second brightest one, whose redshift and magnitude are similar.
A key difference is that, unlike the first target, its line of sight does not contain strong galactic absorbers such as Damped \lya System (DLA, \cite{Peroux2003} that do not follow the Hubble flow that we want to detect, which facilitates the construction of the \lya forest template.
The SB1 sightline does, however, host a Lyman Limit System (LLS) at $z \sim 3.698$ identified through its associated low-ionisation metal absorption (O~\textsc{i}, Fe~\textsc{ii}, Al~\textsc{ii}, Si~\textsc{ii}, reported in Table~\ref{tab:metal_listright}). This system falls within the wavelength range already excluded by the metal masking procedure described in Sect.~\ref{sect:data}, so its impact on the \lya forest template is already accounted for.
Additionally, the right ascensions of the two targets were chosen to allow observations at different times of the year, thus increasing the observability of the experiment throughout the year.

In more detail, the QSO studied in this work, J$212540.96$-$171951.32$, or Super Bright 1 (SB1) throughout, with coordinates (J$2000$) RA 21:25:40.97 and DEC -17:19:51.4, has the identifier QID $860666$ in the QUBRICS database \citep{Calderone2019}.
This super bright QSO has magnitudes $r = 16.664$, $i = 16.505$ \citep{Skymapper2024} and $G_{\mathrm{Gaia DR3}} = 16.853$ \citep{GAIAEDR3} and a reported redshift in \citep{QUBRICS2023} of $z = 3.897$.

The analysis of a second QSO is crucial for several reasons.
Observing QSOs in opposite directions in the sky allows us to investigate the expected uniformity of the redshift drift signal. 
While no detection has yet been achieved, comparing the two measurements helps establish whether the experiment is limited by photon noise or by systematic effects.
The seasonal difference between the observations of the two QSOs provides an additional check for potential atmospheric influences, even if they are minimal.
Furthermore, local motions linked to the peculiar velocities of cosmic structures, such as galaxies or galaxy clusters, can introduce variations in the redshifts of absorption lines that do not have a cosmological origin, contaminating the redshift drift signal.
Analysing two QSOs in this experiment enables us to perform a joint analysis of the datasets, thereby increasing the final measurement precision.
Finally, using two independent targets validates the analysis and joint procedures, which are fundamental for future redshift drift measurements.

\section{Data acquisition and treatment}\label{sect:data}

High-resolution, high S/N spectra of SB1 were obtained using the ESPRESSO spectrograph \citep{Pepe} in single Unit Telescope (UT) mode, with $4\times2$ binning of the detector, i.e. cross-dispersion $\times$ spectral direction. This setup achieves a resolving power of $R \sim 134000-136000$, corresponding to a full width at half maximum (FWHM) of the Line spread function (LSF) of $\Delta v \sim 2.2~\mathrm{km ~s^{-1}}$ in velocity space.

The observations were carried out between July and August 2023, during ESO period P111, setting the first epoch of observations for SB1. A summary of the observations is presented in Table \ref{tab:observations}.

\begin{table*} 
    \centering
    \caption{Summary of single Observing Blocks (OB) of SB1 carried out during the P111 ESO observation period.}
    \label{tab:observations}
    \begin{tabular}{cccccc}
    \hline
        Exposure Start & MJD & t$_{\mathrm{exp}}$ & Grade & Seeing & Airmass\\
                       &  &           [s]     & &  [arcsec] &   \\ 
    \hline
     2023-07-21 05:57:20 & 60146.24815289 & 3438.0 & A & 0.395 & 1.017\\
     2023-07-21 07:01:15 & 60146.29253746 & 3438.0 & A & 0.420 & 1.069\\
     2023-07-24 03:57:33 & 60149.16497110 & 3438.0 & A & 0.550 & 1.101\\
     2023-07-25 04:48:03 & 60150.20004087 & 3438.0 & A & 0.450 & 1.031\\
     2023-07-25 05:53:47 & 60150.24568803 & 3438.0 & A & 0.535 & 1.021\\
     2023-07-25 06:58:29 & 60150.29062090 & 3438.0 & A & 0.450 & 1.089\\
     2023-08-11 05:06:01 & 60167.21251990 & 3438.0 & A & 0.605 & 1.032\\
     2023-08-15 04:32:51 & 60171.18947932 & 3438.0 & A & 0.485 & 1.021\\
     2023-08-15 05:36:39 & 60171.23379563 & 3438.0 & A & 0.525 & 1.091\\
    \hline
    \end{tabular}
\end{table*}

All the observations were reduced using version $3.1.0$ of the ESPRESSO data reduction software (DRS\footnote{\url{https://www.eso.org/sci/software/pipelines/espresso/}}, \cite{DiMarcantonio2018}), as already applied in Paper I for SB2.
With DRS, the spectra obtained are flat-fielded, blaze-corrected, sky subtracted, and wavelength calibrated using laser frequency comb (LFC) frames and the the Fabry-Pérot (FP) etalon.
Velocities are corrected to the solar system barycentre employing the INPOP13c standard ephemeris \citep{INPOP13}.
The order-by-order spectra were optimally extracted in the cross-dispersion direction along the detector rows, preserving the original calibrated wavelength assigned to each pixel. The order-merged spectra were rebinned to a fixed wavelength grid.

\begin{figure*}
    \centering
    \includegraphics[width=\linewidth]{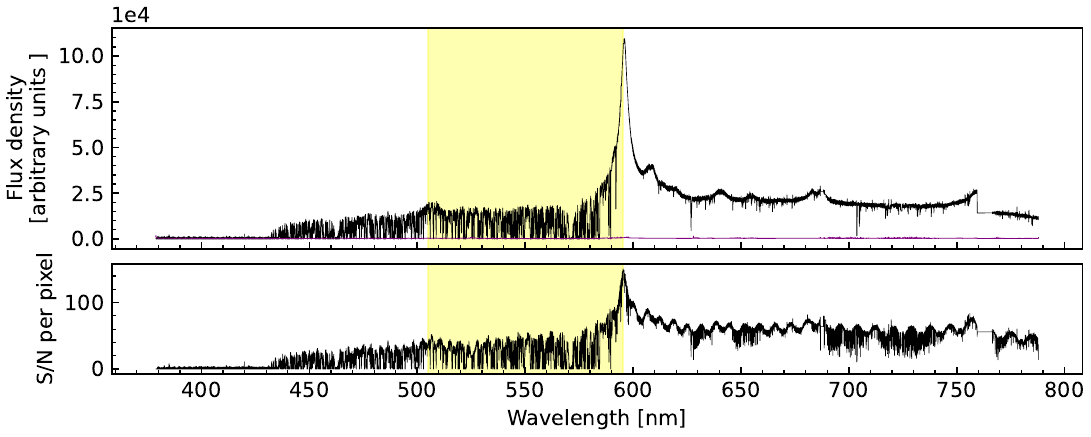}
    \caption{\emph{Top panel}: Combined spectrum of the first epoch of observations of QSO J$212540.96$-$171951.32$. Flux density and flux density error are shown in black and purple, respectively. \emph{Bottom panel}: S/N of the combined spectrum per $1~\mathrm{km ~s^{-1}}$ pixel.}
    \label{fig:spectrum}
\end{figure*}

After reducing the data with DRS, all nine spectra were equalised, i.e. each spectrum's flux was scaled to obtain the same median flux level, in order to eliminate differences in flux levels due to different observation conditions.
Afterwards, the spectra were combined and rebinned to a common wavelength grid with a fixed step of $1 ~\mathrm{km ~s^{-1}}$ using \textsc{Astrocook}\footnote{\url{https://github.com/DAS-OATs/astrocook}} \citep{Cupani2020}, producing the combined first-epoch spectrum used throughout the analysis.
It is important to note that this pixel size barely samples the FWHM at the Nyquist limit, which implies a minor loss of information ($\sim10\%$).
The final spectrum is displayed in Fig.~\ref{fig:spectrum}.
The yellow shaded area highlights the Lyman-$\alpha$ forest considered in this redshift drift analysis, bounded by the Lyman-$\alpha$ and Lyman-$\beta$ emissions of the quasar, namely between $502.29 - 595.31~\mathrm{nm}$.
A more detailed view of the spectral region used in this analysis can be found in Fig.~\ref{fig:LymanFull}.
The final spectrum has a median S/N$\sim49$ per $1~\mathrm{km ~s^{-1}}$ pixel at the continuum level in the forest.
Redwards of the \lya forest, the S/N increases, reaching a median value of S/N$\sim60$ per $1~\kms$ pixel.

The quasar continuum emission was estimated using the \textsc{Astrocook} software through an iterative sigma-clipping procedure.
This approach allows the identification and removal of absorption features while masking sky emission lines, telluric absorption lines or spurious spikes in flux, such as cosmic rays and artefacts.
Manual corrections to the continuum level were applied where necessary.
Telluric and sky emission lines were masked and removed based on the {\sc Skycorr} reference model \citep{Noll}.

\subsection*{Metallic absorption systems in the Lyman-$\alpha$ forest}
\cite{Cristiani2024} demonstrated that the metal absorption systems found in the IGM are affected by non-negligible peculiar accelerations.
Such gaseous structures' dynamics are reflected in the poor stability of the absorption lines they generate in quasar spectra across a long temporal baseline, as the one expected for the redshift drift experiment. 
The authors showed that this effect leads to time-variable velocity shifts in the metal lines up to a few $\cms$ over a $20$-yr baseline, of the same order of magnitude as the cosmological signal.
For this reason, we decided to mask and remove metal-polluted spectral regions in the \lya forest.

The metal lines in the spectrum were identified and removed using \textsc{Astrocook}, first by identifying absorption doublets (e.g. C~\textsc{iv}, Si~\textsc{iv}, Mg~\textsc{ii}) redwards of the \lya emission, and subsequently adding associated ionic transitions at the same redshift across the spectrum. 
All the identified absorption systems are reported in Table \ref{tab:metalsysts}.
The natural next step after their identification is to fit them with Voigt profiles.
However, the accurate modelling of metal lines in the \lya forest requires a complete modelling of the blended H~\textsc{i} absorption as well, which is generally time-consuming and complicated by the high density of overlapping lines.
Following the findings of \cite{Cristiani2024}, which show that metallic lines can introduce significant noise due to peculiar accelerations, we excluded these regions from our analysis by masking them in velocity space.
The factor $f_{\rm Ly\alpha}$, which represents the fraction of the \lya forest considered after masking the undesirable regions, is therefore in this case $f_{\rm Ly\alpha} = 0.7719$.

Despite the metallic transitions within the \lya forest being masked out for the redshift drift analysis, we nevertheless fitted those outside the \lya forest with Voigt profiles using \textsc{Astrocook}, so they can be used for other scientific applications.
Table \ref{tab:metal_listright} reports the results of the Voigt fitting carried out with \textsc{Astrocook} of all the metal transitions detected outside the \lya forest ($\lambda > 595.31~\mathrm{nm}$, i.e. redwards of the \lya forest).
In addition to the name of the transition, the table also includes the redshift and its uncertainty, the logarithmic column density and its uncertainty and the Doppler $b$-parameter and its uncertainty.

\begin{table}[h]
    \centering
        \caption{Ionic species identified in the metallic absorption systems of the QSO J$212540.96$-$171951.32$ spectrum, grouped by their respective redshift.}
    \begin{tabular}{cr}
    \hline
        $z$ & Atomic Species \\
        \hline
         0.74 &                           Mg \textsc{ii}\\
         2.02 &                           C \textsc{iv}\\
         2.56 &                           C \textsc{iv}\\
         2.59 &                           Al \textsc{ii}, C \textsc{ii}, C \textsc{iv}, Si \textsc{ii}, Si \textsc{iv}\\
         2.80 &                           Al \textsc{ii}, Al \textsc{iii}, C \textsc{ii}, C \textsc{iv}, Fe \textsc{ii}, O \textsc{i}, Si \textsc{ii}, Si \textsc{iii}, Si \textsc{iv}\\
         2.87 &                           C \textsc{iv}\\
         3.07 &                           C \textsc{iv}\\
         3.10 &                           C \textsc{iv}\\
         3.22 &                           C \textsc{iv}, N \textsc{ii}\\
         3.25 &                           C \textsc{iv}, Si \textsc{iii}, Si \textsc{iv}\\
         3.30 &                           C \textsc{iv}\\
         3.32 &                           C \textsc{iv}\\
         3.35 &                           C \textsc{iv}\\
         3.42 &                           C \textsc{iv}\\
         3.50 &                           C \textsc{iv}\\
         3.55 &                           C \textsc{ii}, C \textsc{iii}, C \textsc{iv}, N \textsc{iii}, Si \textsc{iii}, Si \textsc{iv}\\
         3.58 &                           C \textsc{iv}\\
         3.60 &                           C \textsc{iv}\\
         3.64 &                           Al \textsc{ii}, C \textsc{ii}, C \textsc{iv}, Fe \textsc{ii}, O \textsc{i}, Si \textsc{i}, Si \textsc{ii}, Si \textsc{iii}, Si \textsc{iv}\\
         3.68 &                           Al \textsc{ii}, C \textsc{ii}, C \textsc{iv}, Fe \textsc{ii}, Si \textsc{iv}\\
         3.70 &                           Al \textsc{ii}, C \textsc{ii}, C \textsc{iv}, Fe \textsc{ii}, O \textsc{i}, Si \textsc{ii}, Si \textsc{iv}\\
         3.73 &                           C \textsc{ii}, C \textsc{iii}, C \textsc{iv}, Si \textsc{ii}, Si \textsc{iii}, Si \textsc{iv}\\
         3.77 &                           C \textsc{iii}, C \textsc{iv}, Si \textsc{ii}, Si \textsc{iii}, Si \textsc{iv}\\
         3.80 &                           C \textsc{iv}, Si \textsc{iv}\\
   
    \hline
    \end{tabular}
    \label{tab:metalsysts}
\end{table}

\section{Template of the first observation epoch}\label{sect:model}

\subsection{Motivation for a Savitzky-Golay filter-based template approach}

To measure variations in velocity between spectra obtained at different epochs, it is convenient to define a common reference spectrum against which all the observations can be evaluated.
A natural approach in the literature is the pixel-by-pixel flux difference method (\cite{Bouchy2001, Liske2008} and Paper I of this experiment, \cite{Trost2025}), which relies on the direct computation of flux residuals between two independent epochs.
In this paper, we adopt an alternative but conceptually related approach, based on the construction of an empirical spectral template from the first observation epoch.

We emphasise that the filter-based template approach is not intended to extract any additional information from the data compared to the standard pixel-by-pixel approach. Both methods ultimately rely on the comparison of flux differences and are therefore subject to similar limitations, including uncertainties in the continuum estimation and outlier pixels.

The filter-based procedure used to construct the template presented in this paper also introduces correlations between neighbouring pixels. As with any template constructed through smoothing or the combination of neighbouring spectral information, this reduction of fluctuations comes at the cost of introducing correlations between adjacent pixels. Throughout this work, the model is interpreted as a reference spectrum rather than as an independent noisy observation.

One practical motivation for adopting a smoothed template is to define a fixed reference spectrum with reduced small-scale noise fluctuations.
In a direct pixel-by-pixel comparison, the statistical uncertainty of the velocity shift measurement reflects the contribution of photon noise from both spectra. Specifically, it includes the flux error from both the first and second epochs.
In the present approach, the template is constructed by smoothing the first epoch spectrum, suppressing high-frequency, small-scale stochastic fluctuations while preserving the large-scale structural profiles of the Lyman-$\alpha$ absorption features, which contain the relevant information about velocity.

Furthermore, adopting a single, fixed reference template establishes a unified framework against which all subsequent epochs can be consistently compared, enabling a direct comparison of all epochs against a common reference, avoiding the need for pairwise comparisons between spectra. This is particularly relevant in the context of future redshift drift experiments, in which it will be necessary to analyse multiple observations spanning long time intervals. Our approach is then conceptually analogous to cross-correlation and template-matching techniques used in high-precision stellar radial velocity analyses, where all observations are evaluated against a common reference spectrum.
The performance of the template-based approach is assessed in the following sections through internal consistency tests, a comparison of the SB1 results obtained with the template-based and pixel-by-pixel formalisms and an application of the template-based approach to the independent two-epoch SB2 dataset, allowing a comparison with the results presented in Paper I.

\subsection{Savitzky-Golay filter-based template construction}

\begin{figure}[h]
    \centering
    \includegraphics[width=\linewidth]{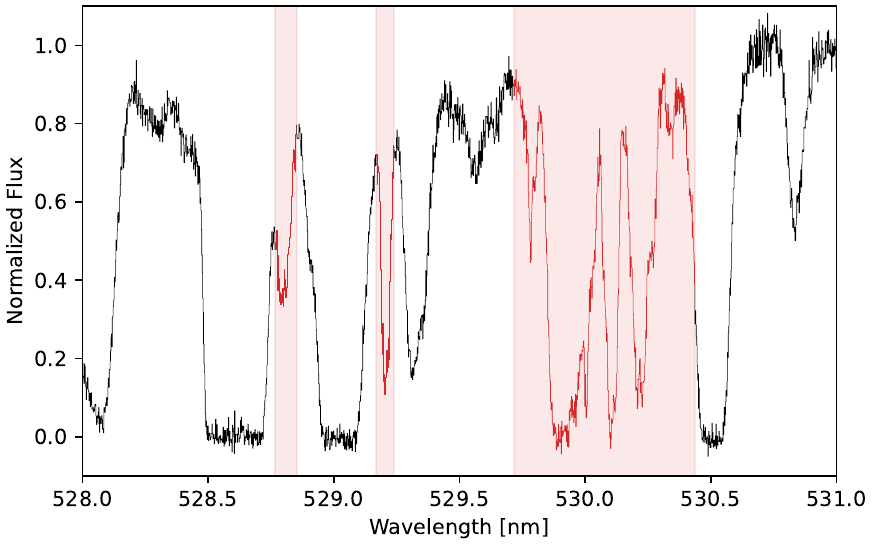}
    \caption{A portion of the \lya forest spectrum, specifically between $528$ and $531~\mathrm{nm}$. The black line is the combination of the spectra from the first observation epoch without the metals. The red areas are regions removed from the spectrum due to the presence of metal absorptions.}
    \label{fig:SpecRegion}
\end{figure}

As discussed in the Sect.~\ref{sect:data}, we decided not to perform a detailed Voigt profile fit of the identified metallic absorption lines for the redshift drift analysis itself,
due not only to their modelling complexity but also to their instability, as studied by \cite{Cristiani2024}.
Instead, we constructed a high S/N template of the quasar spectrum to provide an empirical reference for the \lya forest.
For this purpose, the template of the first observation epoch was based on a Savitzky-Golay (SG) filter \citep{SavitzkyGolay}, following the non-uniform spacing data adaptation developed by \cite{AzevedoSilva}.
This decision was motivated by our goal of recovering the underlying shape of the absorption lines while suppressing observational noise structures along the spectrum.
Since classical SG filters assume uniformly sampled data, an adaptation was necessary due to the presence of masked regions, resulting from removed metal absorption lines described in Sect.~\ref{sect:data}, and the non-uniform wavelength spacing between successive wavelength bins.
Fig.~\ref{fig:SpecRegion} illustrates both the spectral noise we aim to smooth and the masked regions (shaded in red) that were excluded from the template.

The classic SG filter smooths the data by fitting a polynomial approximation based on local least-squares through subsets of data.
The polynomial that computes the new smoothed data point for each measurement is calculated within an equal and fixed number of points before and after the data point that is being smoothed.
In our case, and following the approach by \cite{AzevedoSilva}, we have non-uniform sampling and the number of points per window is not constant.
Defining that we want to compute the smoothed value of the central data point $x_{0}$ from the polynomial fit of the points within the window $\{x_{-N},\cdots,x_{0},\cdots,x_{M}\}$, we can generalise the $n$th-degree polynomial as
\begin{equation}
    P_n(x) = a_0  + a_1 x + a_2x^2 + \cdots + a_nx^n  \,.
\end{equation}
In order to fit a polynomial to the data, in matrix form, we get
\begin{gather}\label{eq:matrix}
\left[ \begin{array}{cc} y_{-N} \\ \vdots \\ y_0 \\ \vdots \\ y_M \end{array} \right] =
\begin{bmatrix} 
x_{-N}^0 & x_{-N}^1 & x_{-N}^2 & \cdots & x_{-N}^n \\ 
                         & \vdots \\
                x_{0}^0 & x_{0}^1 & x_{0}^2 & \cdots & x_{0}^n \\ 
                         &  \vdots \\
                x_{M}^0 & x_{M}^1 & x_{M}^2 & \cdots & x_{M}^n \end{bmatrix}
\left[ \begin{array}{c} a_0 \\ a_1 \\ \vdots \\ a_n \end{array} \right].
\end{gather}
Here, $y_i$ denotes the observed flux at position $x_i$ and $x_i^j$ is the $j$-th power of the position $x_i$, where $j=0,1,...,n$.
The matrix represents the basis of a polynomial fit applied to the local data window, and the vector $\mathbf{a}$ contains the polynomial coefficients to be determined.
Since we are unable to obtain an exact analytical solution of Eq.~\ref{eq:matrix}, we instead determine the coefficients that yield the best-fitting polynomial by minimising the least-squares criterion. This is achieved by minimising the normal equations matrix $\mathbf{(y -Xa)^T (y -Xa)}$. The matrix differentiation will result in:
\begin{equation}
    \mathbf{a = (X^TX)^{-1} X^T y} \,.
\end{equation}
Through this method, we can then compute the coefficients of the best-fit polynomial at each point and therefore determine the new smoothed data points for the high S/N template with non-uniform sampling.

\begin{figure}[h]
    \centering
    \includegraphics[width=\linewidth]{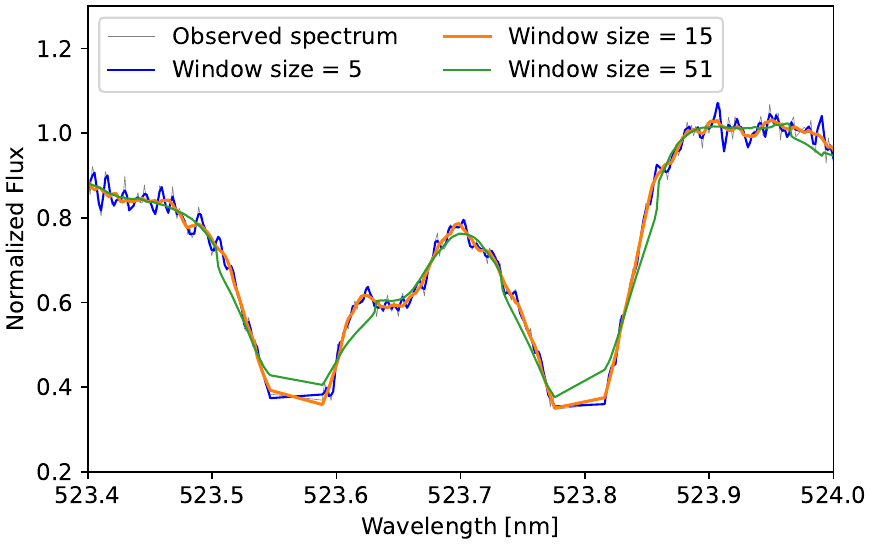}
    \caption{Zoomed-in region of the \lya forest SB1 spectrum, showing the adapted SG fits with different window sizes (second-degree polynomial fixed). The observational data are shown in grey, and the blue, orange, and green lines correspond to window sizes of $5$, $15$, and $51$ bins, respectively.}
    \label{fig:Window}
\end{figure}

The SG filter adapted by \cite{AzevedoSilva} builds on the \texttt{scipy.signal.savgol\_filter} function from Python's \texttt{scipy} package, extending its functionality to deal with irregularly spaced data.
This function takes as inputs the wavelengths and corresponding fluxes, as well as the \texttt{window\_length} and \texttt{polyorder} parameters, which correspond to the size of the filter window (i.e. the number of bins in the window) and the order of the polynomial used to fit the data, respectively. 
To select the parameters for our QSO \lya forest template, we decided to set a second-degree polynomial, as it performs an effective smoothing of the flux while preserving the absorption features, keeping simplicity and being less susceptible to overfitting.
We also tested polynomials of third degree and higher, which yielded only marginal improvements in the residuals but introduced few spurious oscillations and increased sensitivity to noise, especially in low S/N regions. Therefore, the second-degree polynomial was retained as the most robust and stable choice.
Having fixed the polynomial degree to two, we determined the window size using a quantitative criterion. Specifically, we selected the window that minimises the absolute difference between the standard deviation, $\sigma$, of the normalised residuals (i.e. the difference between the template and the observed flux, divided by the flux uncertainty) and the unity, i.e.
\begin{equation}
    \mathrm{window} = \arg \min \lvert \sigma(\mathrm{window}) - 1 \rvert.
\end{equation}
This criterion ensures that the residuals between the template and the observed spectrum are statistically consistent with the estimated flux uncertainties. The window size was explored over the range $3$ to $51$ bins, yielding an optimal value of $15$ bins, for which $\sigma = 0.986$.
We note that $\sigma$ varies slowly with window size in the vicinity of the optimum value, such that neighbouring values (e.g. $13$–$17$ bins) produce very similar results.
We have verified that the key results of this experiment, namely the measured velocity shifts $\Delta v$ and the single-epoch velocity uncertainty $\sigma_{SE}$, remain stable within this range, indicating that the results are not sensitive to the precise choice of window size.
The window size plays a critical role in balancing the smoothing of the spectrum and the preservation of absorption structures, as demonstrated in Fig.~\ref{fig:Window}.
Values below $\sim15$ bins make the template more sensitive to small\-scale variations in flux, increasing the risk of overfitting to local noise (blue fit).
On the other hand, larger window sizes result in stronger smoothing, which can lead to the suppression of narrow absorption features and underfitting of the template (green fit).
The adopted value therefore reflects an optimal compromise between these two regimes, consistent with the quantitative criterion defined above.

\begin{figure}[h]
    \centering
    \includegraphics[width=\linewidth]{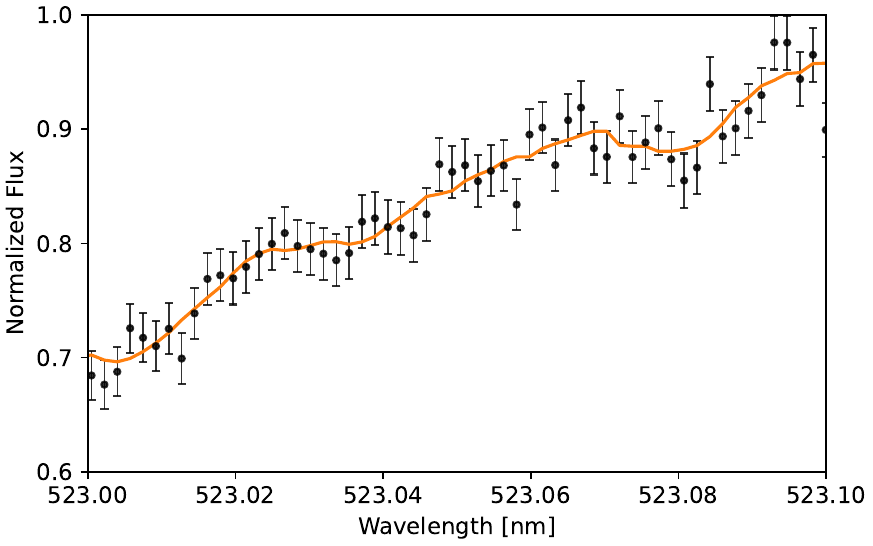}
    \caption{A portion of the \lya forest template and data, specifically between $523$ and $523.1~\mathrm{nm}$. The observed flux and associated error bars are represented in black. The orange line indicates the derived template.}
    \label{fig:MC_SG_Model}
\end{figure}

Once the parameters of the adapted SG smoothing procedure were defined, we applied it to construct the template for the first epoch of SB1 observations. To obtain a fixed and noise–suppressed representation of the forest, we combined the adapted SG filter with a Monte Carlo (MC, \cite{MC}) procedure. 
Specifically, we generated 400\footnote{The number of realisations was chosen to ensure the statistical stabilisation of the final template. Because the template is the average of these independently smoothed realisations, we tracked its pixel-by-pixel variation as $N$ increased. Beyond 400 iterations, adding further realisations yields negligible changes to the final template flux.} realisations of the observed first epoch spectrum by adding Gaussian noise, according to the measured flux uncertainties, to the flux at each wavelength. For each realisation, the SG filtering procedure was applied again to construct a new template realisation. The noise was defined as a random variable obtained from a normal distribution with zero mean and a standard deviation equal to the observed flux uncertainty.
The adapted SG smoothing filter was applied to each realisation, yielding a distribution of smoothed flux at each wavelength.
The final template was defined as the mean of these distributions.
Throughout this work, we assume the template to be a smooth and noise-suppressed representation of the \lya forest. Therefore, neither an additional template uncertainty nor the covariance between neighbouring pixels introduced by the smoothing procedure is propagated, as it is used as a reference and not for measuring pixel-level noise.
This reflects the purpose of the template as a fixed reference spectrum, built from the combined high-S/N data, rather than as a spectrum that retains pixel-level observational noise.
Fig.~\ref{fig:MC_SG_Model} shows the resulting template within the wavelength range $523$-$523.1~\mathrm{nm}$.

\begin{figure}[h]
    \centering
    \includegraphics[width=\linewidth]{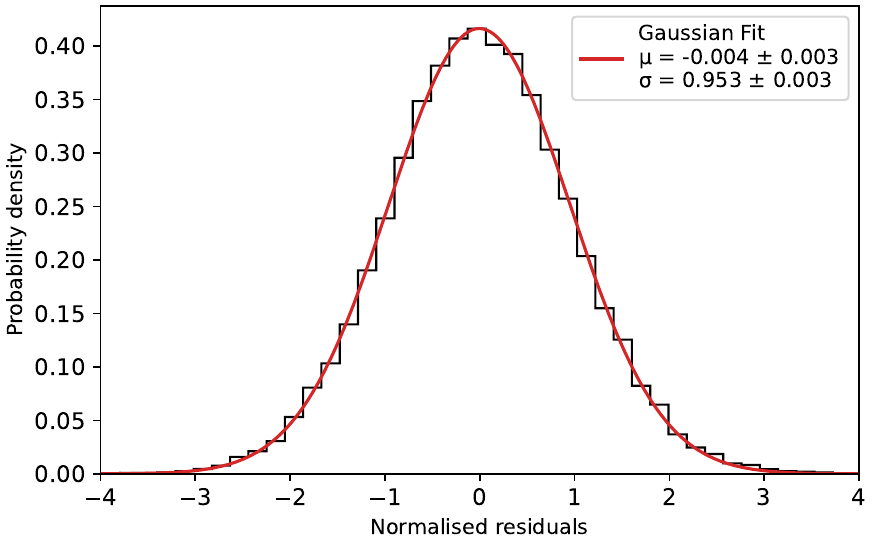}
    \caption{Histogram of the normalised residuals between the template and the observational data (black line). The red line represents the Gaussian fit of the distribution, with parameters $\mu = -0.004 \pm 0.003$ and $\sigma = 0.953 \pm 0.003$.}
    \label{fig:Gaussian}
\end{figure}

Fig.~\ref{fig:Gaussian} displays the histogram of the normalised residuals between the observed spectrum and the template, where each residual is divided by the corresponding flux uncertainty $\sigma_{\mathrm{obs}}$. 
The red line represents the histogram's Gaussian fit.
It can be seen that the distribution has its centre, $\mu$, at approximately zero and a standard deviation, $\sigma$, of approximately one, indicating that the adopted template construction does not introduce systematic biases and provides an appropriate representation of the forest.

\section{Single-epoch velocity uncertainty}\label{sect:vel_unc}

To assess the uncertainty of velocity measurements, we start by defining the velocity shift for an individual spectrum relative to a reference template. For a given spectrum $i$, this velocity shift, $\delta v_i$, represents the shift required to align that spectrum with the template. Here, the template is assumed to represent a noise-free reference of the \lya forest along the sightline.
Using this definition, the velocity shift between two spectra can be expressed as
\begin{equation}
    \Delta v = \delta v_{j} - \delta v_i \,,
\end{equation}
where $\delta v_{i}$ and $\delta v_j$ are the velocity shifts of two independent spectra (or subsets) relative to the same template, with associated uncertainty $\sigma_{{SE}_{i}}$ and $\sigma_{{SE}_{j}}$, respectively. 
The quantity $\Delta v$ is the observable that would be used when comparing different epochs to measure a potential redshift drift.

\begin{figure}[h]
    \centering
    \includegraphics[width=\linewidth]{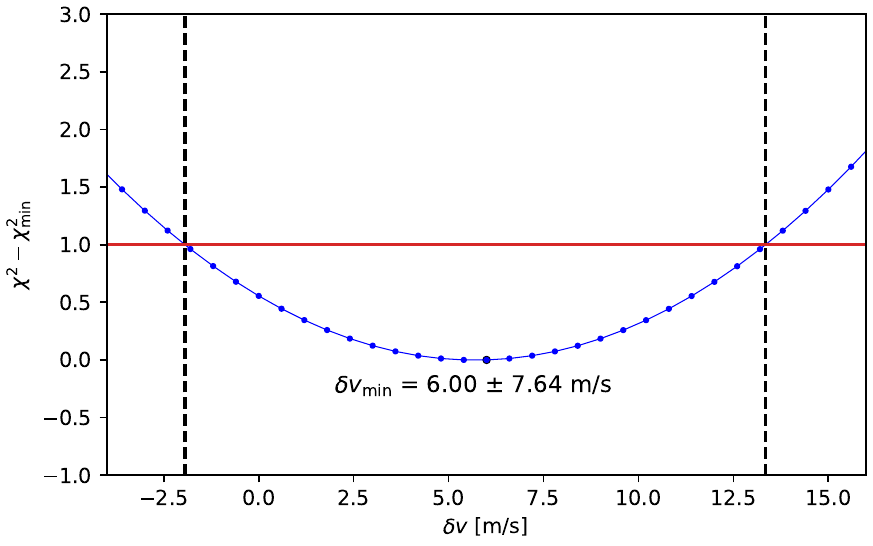}
    \caption{$\chi^2-\chi_{\mathrm{min}}^2$ between the observed spectrum and the shifted template as a function of the velocity shift $\delta v$ applied to the template. The curve reaches its minimum at $\delta v=6.00~\mathrm{m ~s^{-1}}$, corresponding to a single-epoch velocity uncertainty $\sigma_{SE} =7.64~\mathrm{m ~s^{-1}}$. The $\chi^2-\chi_{\mathrm{min}}^2$ curve is obtained by directly evaluating the $\chi^2$ statistic on a grid of 1001 velocity shifts between $-300$ and $300~\mathrm{m ~s^{-1}}$, with markers indicating the sampled points.}
    \label{fig:Chi2}
\end{figure}

Using the real data collected from the first observation epoch and the template constructed, as described in Sect.~\ref{sect:model}, we estimated the achievable single-epoch velocity uncertainty, $\sigma_{SE}$, through the SB1's \lya forest.
Conceptually, we defined $\sigma_{SE}$ as the uncertainty associated with measuring a velocity shift between a finite S/N spectrum and an idealised noise-free reference, given the data quality and instrumental characteristics. As such, it represents a proxy for the achievable radial velocity uncertainty in a single epoch, given the data quality and instrumental characteristics, and does not capture any differences (cosmological or not) between two epochs.
It does not represent any physical or cosmological quantity but serves as a benchmark for forecasting multi-epoch performance.
In practice, $\sigma_{SE}$, is estimated by minimising the $\chi^2$ statistic between the template and the acquired data
\begin{equation}
\chi^2(\delta v) = \sum_i \frac{\left[f_{\mathrm{template}}(\lambda_i, \delta v) - f_{\mathrm{obs}}(\lambda_i)\right]^2}{\sigma_{\mathrm{obs}}(\lambda_i)^2},
\label{eq:chi2_1epoch}
\end{equation}
where $f_{\mathrm{obs}}(\lambda_i)$ and $\sigma_{\mathrm{obs}}(\lambda_i)$ are the observed flux and its uncertainty at each wavelength $\lambda_i$ an $f_{\mathrm{template}}(\lambda_i, \delta v)$ is the flux of the template at the same wavelength for a velocity shift $\delta v$.
A systematic velocity shift, $\delta v$, was applied to the template
within the range of $-300$ to $300~\mathrm{m ~s^{-1}}$, using the expression $\lambda_{\mathrm{shift}} = \lambda_{\mathrm{obs}}\left(1 + \frac{v_{\mathrm{shift}}}{c}\right)$.
The shifted template was interpolated by cubic splines\footnote{The interpolation was performed with the third degree of the spline fit, $k$. We tested with different degrees of the spline fit in the range of $1$ to $5$ and all yielded consistent single-epoch velocity uncertainty values within $0.1~\mathrm{m ~s^{-1}}$ of each other. For this reason, we opted for cubic spline interpolation, as it allows smoothing the interpolation without oscillating too much.} on the original pixel grid using \texttt{scipy.interpolate.splrep}, provided within the widely used Python package \texttt{scipy}.
For each velocity shift step, we computed the corresponding $\chi^2$ value between the observation data and the shifted template.
The velocity shift is sampled uniformly across the explored range, ensuring a sufficiently fine grid to accurately resolve the shape of the $\chi^2(\delta v)$ profile around its minimum.
Minimising $\chi^2$ as a function of velocity shift $\delta v$ allowed us to estimate a best-fit velocity shift and its single-epoch velocity uncertainty $\sigma_{SE}$.
Since the template was built directly from the observational data, the best-fit velocity shift naturally converges close to zero.
This behaviour is clearly illustrated in Fig.~\ref{fig:Chi2}, where the $\chi^2(\delta v)$ profile reaches its minimum at $\delta v=6.00~\mathrm{m ~s^{-1}}$.
For visual clarity, the vertical axis in Fig.~\ref{fig:Chi2} shows $\chi^2-\chi_{\mathrm{min}}^2$, which normalises the curve without affecting the location of the minimum.

The single-epoch velocity uncertainty $\sigma_{SE}$ was estimated using the standard $\chi^2_{\mathrm{min}}+1$ criterion, appropriate for the variation of a single parameter, $\delta v$.
To compute the reduced $\chi^2$ we took $N_{\mathrm{dof}}=N_{\mathrm{data}}-1$, where $N_{\mathrm{data}}=34277$ corresponds to the number of spectral pixels effectively used in the $\chi^2$ computation after applying the masking procedure, which removes contaminated regions and bad pixels.
The resulting reduced $\chi^2$ value at the minimum is $\chi_{\mathrm{red}}^2=0.93$.
Given the large number of degrees of freedom involved ($N_{\rm dof}=34\,276$), $\chi_{\mathrm{red}}^2$ formally departs from unity by $9.2\sigma$ under the naive assumption that $\chi^2_{\rm red}$ follows a distribution with mean $1$ and $\sigma=\sqrt{2/N_{\rm dof}}$. However, this naive expectation does not account for the fact that the template is constructed from the same data against which it is subsequently compared.
The resulting correlation between the template and the data is ignored in Eq.~\ref{eq:chi2_1epoch}, causing a downward bias in the expected value of $\chi^2_{\rm red}$.

To quantify this bias, we performed a Monte Carlo bootstrap test. We generated 400 noisy realisations of the SB1 spectrum consistent with the measured flux uncertainties, rebuilt the SG-filter template independently for each realisation following the procedure of Sect.~\ref{sect:model} and computed $\chi^2_{\rm red}$ between each realisation and its own resulting template. This yields a null expectation of $\langle\chi^2_{\rm red}\rangle=0.881\pm0.007$, rather than 1. Against this corrected null, the observed value of $0.93$ departs by $\sim6.56\sigma$, possibly reflecting artefacts in the data that are not fully captured by the pipeline-provided flux uncertainties.

The SG filter-based template approach yielded a drift between the observational data and the template that is consistent with zero, as expected, and a corresponding single-epoch velocity uncertainty of $\sigma_{SE} =7.64~\mathrm{m ~s^{-1}}$.

\subsection*{Comparison with the pixel-by-pixel method}\label{subsec:pixbypix_SB1}

As an independent validation of the single-epoch velocity uncertainty derived from the template-based method, we applied the pixel-by-pixel method used in Paper I directly to the SB1 first-epoch spectrum, using the template of Sect.~\ref{sect:model} as the reference.
Unlike in Paper I, where the method was applied by comparing two observational epochs, here the observed spectrum is compared directly with the SG-filter-based template. For each pixel $i$, the velocity shift is estimated from the difference between the observed and template fluxes, divided by the local derivative of the template with respect to wavelength and converted into velocity units
\begin{equation}
\Delta v_i =
\frac{f_i-f_{\mathrm{template},i}}
{\left.\dfrac{\mathrm{d}f_{\mathrm{template}}}{\mathrm{d}\lambda}\right|_i}
\frac{c}{\lambda_i}.
\end{equation}
where $f_i$ and $f_{\mathrm{template},i}$ are the normalised observed and template fluxes, respectively and $c$ is the speed of light.
The uncertainty for each pixel is obtained by propagating the observed flux uncertainty, assuming the template to be errorless
\begin{equation}
\sigma_{\Delta v_i} =
\left|
\frac{c}{\lambda_i\left(\mathrm{d}f_{\mathrm{template}}/\mathrm{d}\lambda|_i\right)}
\right|
\sigma_{f_i}.
\end{equation}
The individual pixel velocity shifts are then combined through an inverse variance-weighted mean, with the uncertainty on the resulting mean given by the inverse square root of the sum of the weights. Only pixels at wavelengths common to the observed spectrum and the template are considered, and pixels at the boundaries between spectral chunks are excluded because the numerical derivative of the template is not considered reliable in these regions.
Applied to $N=35\,136$ pixels\footnote{This pixel count differs slightly from $N_{\rm data}=34\,277$ used in Sect.~\ref{sect:vel_unc} due to differences in the pixel selection and masking procedures adopted by the two methods.}, this yields $\Delta v = (1.80 \pm 7.36)~\ms$, in close agreement ($\sim4\%$ difference) with the single-epoch velocity uncertainty $\sigma_{SE}=7.64~\ms$ obtained with the template-based method.

The close agreement between the two methods provides an independent consistency check of the template-based result. Both methods yield comparable single-epoch velocity uncertainties and show a similarly large deviation from the predicted photon-noise uncertainty, of $\sim43\%$ and $\sim38\%$ for the template-based and pixel-by-pixel methods, respectively.

\section{Expected velocity shift and its predicted uncertainty}\label{sect:theo_pred}

For a $\Lambda$CDM~Universe \citep{Planck2018}, the expected cosmological redshift drift in the Lyman-$\alpha$ forest at $z=3.532$ is $\dot{z}=-6.5\times10^{-11} ~{\rm yr^{-1}}$, which corresponds to a velocity drift of $\dot{v}=-0.43 ~\mathrm{cm~s^{-1}yr^{-1}}$. 
Assuming that the mean baseline of our experiment is $\Delta t = 2$ years, the expected velocity shift between the two epochs is $\Delta v = -0.86~\cms$. 

Furthermore, the expected precision in the velocity shift measurement for an ELT experiment based on a set of quasars at different redshifts can be estimated according to \cite{Liske2008}.
Following the adaptation made in Paper I for the ESPRESSO Redshift Drift Experiment, the predicted uncertainty in the velocity shift measurement is given by
\begin{equation}\label{eq:vel_uncertainty_liske}
    \sigma_v = g\times 2 \left(\frac{\textrm{S/N}}{4057}\right)^{-1}\left(\frac{N_{\rm QSO}}{30}\right)^{-0.5}\left(\frac{1+z_{\rm QSO}}{5}\right)^{-\gamma} f_{\rm Ly_{\alpha}} ^{-0.5} ~\textrm{[cm s}^{-1}].
\end{equation}
Given that we currently have only one observation epoch and this equation admits two epochs, we will assume that the median S/N of the second epoch is equal to the first one, i.e. $\text{S/N}_\text{Epoch1} = \text{S/N}_\text{Epoch2} \sim 49$, and therefore the median S/N of the combined spectrum will be $\text{S/N}_{\text{Tot}} = \left[{(\text{S/N}_\text{Epoch1})^2 + (\text{S/N}_\text{Epoch2})^2}\right]^{1/2} = 69.30$ per $1~\kms$ pixel per object at the continuum level.
Similarly to the SB2 estimation, the number of QSOs in the sample is $N_{\rm QSO}=1$.
The SB1 redshift is $z_{\rm QSO}=3.897$ and since $z_{\rm QSO} \leq 4$ the evolutionary index is $\gamma = 1.7$.
The $f_{\rm Ly_{\alpha}}$ factor represents the fraction of the \lya forest considered after masking the undesirable regions, which in our case is $f_{\rm Ly_{\alpha}} = 0.7719$.
The $g$ factor, called the form factor, depends on the observation strategy. In this case, we will assume $g=1$, corresponding to the scenario in which half of the exposures are carried out at the beginning of the experiment and the other half at the end, i.e. equally distributed.
Assuming all the values described and using Equation \ref{eq:vel_uncertainty_liske}, we obtain a predicted uncertainty in the velocity shift measurement of $\sigma_v =7.56~\mathrm{m ~s^{-1}}$, limited by photon noise.
It is important to note that this prediction should not be taken as definitive, as it relies on idealised assumptions. In particular, it does not account for any additional sources of noise or systematic errors.

However, the predicted uncertainty in the velocity shift measurement $\sigma_v$ is not directly comparable to the single-epoch velocity uncertainty $\sigma_{SE}$ derived in Sect.~\ref{sect:vel_unc}.
In contrast to the predicted uncertainty in the velocity shift measurement $\sigma_v$, where the uncertainty is obtained by comparing two spectra with similar noise characteristics, the single-epoch velocity uncertainty $\sigma_{SE}$ represents the limiting case where one of the spectra is effectively noise-free, i.e. an ideal reference.
Under the assumption that the S/N scales with the square root of exposure time, the expected uncertainty in the single-epoch case can be related to the two-epoch estimate by a factor of $\sqrt{2}$. In the limit where one spectrum has effectively infinite S/N, the expected uncertainty is reduced by a factor of $\sqrt{2}$ relative to the case of two spectra with equal S/N.
This yields an expected value for the single-epoch velocity uncertainty of $\sigma_{SE}=\sigma_v /\sqrt{2}=5.35~\mathrm{m ~s^{-1}}$.
Comparing this value with the measured result from Sect.~\ref{sect:vel_unc}, $\sigma_{SE} =7.64~\mathrm{m ~s^{-1}}$, we find that the observed uncertainty is higher than the predicted uncertainty by approximately $43\%$. This reflects the fact that the real \lya forest along this sightline deviates from the idealised assumptions underlying the \cite{Liske2008} formalism.
Several effects may contribute to this discrepancy.
The \lya forest in this sightline exhibits significant clustering and line blending, which reduces the effective velocity sensitivity compared to the statistically uniform absorption field assumed in the \cite{Liske2008} formalism.
In particular, \citet{Liske2008} demonstrated through simulations with realistic line clustering that this effect can significantly increase $\sigma_v$, depending on the specific clustering properties along a given sightline.
Although there are no DLAs, the sightline hosts an LLS at $z \sim 3.698$, identified via its associated low-ionisation metal absorption, which falls within the metal masked regions of Sect.~\ref{sect:data},and the elimination of metals and bad pixels compromises the achievable accuracy. 
This effect is partially accounted for in the $f_{\rm Ly\alpha} = 0.7719$ factor, which reflects the  masking of contaminated regions.
The spectrum shows a proximity effect near the quasar redshift, with a reduced density of absorption features redward of $\lambda \sim 590$ nm. This proximity zone, typically extending several nanometres in the observed frame, further reduces the available velocity information compared to a forest with uniform line density.
The combination of these sightline-specific effects plausibly accounts for the observed $\sim43\%$ discrepancy.

A more realistic comparison with the predicted photon-noise uncertainty from \cite{Liske2008} can be made using the SB2 observations, presented in Paper I, for which both observation epochs are available.
In that case, and considering that $38\%$ of the total exposure time was acquired during the first epoch and $62\%$ during the second, and that the combined spectrum reaches a median S/N $\sim86$ per $1~\kms$ pixel (considerably higher than the value used for the SB1 forecast), the expected maximum uncertainty allowed by photon noise on the SB2's current dataset is $\sigma_v =5.95~\mathrm{m ~s^{-1}}$. 
The measured velocity shift reported in Paper I is $\Delta v = -2.67 \pm 6.64~\mathrm{m ~s^{-1}}$ from the pixel-by-pixel method and $\Delta v = -1.25^{+4.44}_{-4.46}~\mathrm{m ~s^{-1}}$ from the model-ensemble method.
Both results are consistent with zero within the uncertainties.
The uncertainty obtained with the pixel-by-pixel method is close to the predicted photon-noise uncertainty, while the model-ensemble method yields a smaller uncertainty.

Importantly, the discrepancy found for SB1 is consistent with the intrinsic properties of this particular sightline and, given the close agreement between the template-based and pixel-by-pixel estimates, does not provide evidence for a flaw in the template-based methodology itself. Indeed, for our second sightline, SB2, the difference between the template-based measurement of $\sigma_{SE}$ (Sect.~\ref{sect:SB2analysis}) and its predicted single-epoch uncertainty is significantly smaller, at $\sim21.5\%$. This agreement suggests that the experiment is currently operating close to the photon-noise limit and supports the reliability of the methodology adopted within the ESPRESSO Redshift Drift Experiment.

\section{Expected uncertainty in the velocity shift measurement as a function of S/N}\label{sect:SNfunction}

The single-epoch velocity uncertainty $\sigma_{SE} = 7.64~\ms$ measured in Sect.~\ref{sect:vel_unc} already provides the key quantity needed to forecast the uncertainty in the velocity shift measurement for any future two-epoch combination with SB1.
Since $\sigma_{SE}$ scales as $\mathrm{S/N}^{-1}$, the single-epoch velocity uncertainty of any future epoch with median $\mathrm{S/N}_{E2}$ is given by
\begin{equation}
    \sigma_{SE_{E2}} = \sigma_{SE_{E1}} \times \frac{\mathrm{S/N}_{E1}}{\mathrm{S/N}_{E2}},
\end{equation}
where $\sigma_{SE_{E1}} = 7.64~\ms$ and $\mathrm{S/N}_{E1} = 49$ correspond to the single-epoch velocity uncertainty and the S/N of first observation epoch.
No simulations are required to establish this scaling. The inverse proportionality between $\sigma_{SE}$ and S/N follows directly from the photon-noise limited nature of the measurement.
In the regime where the uncertainty is dominated by photon noise, doubling the S/N halves the velocity uncertainty.
The normalisation of this scaling is fully determined by the measured value $\sigma_{SE_{E1}} = 7.64~\ms$ from Sect.~\ref{sect:vel_unc}, which already encodes the specific properties of this sightline, i.e. its line density, velocity structure, and the actual noise characteristics of the observed spectrum.
Any future epoch observed with the same instrument and a median S/N of $\mathrm{S/N}_{E2}$ will therefore have a single-epoch velocity uncertainty given simply by rescaling $\sigma_{SE_{E1}}$ by the ratio $\mathrm{S/N}_{E1} ~/~ \mathrm{S/N}_{E2}$.

The uncertainty in the velocity shift measurement combining the first epoch 
with a second epoch with a median $\mathrm{S/N}_{E2}$ is then given by
\begin{equation}
    \sigma_v(\mathrm{S/N}_{E2}) = \sqrt{\sigma_{SE_{E1}}^2 + \sigma_{SE_{E2}}^2},
\end{equation}

\begin{figure}[h]
    \centering
    \includegraphics[width=\linewidth]{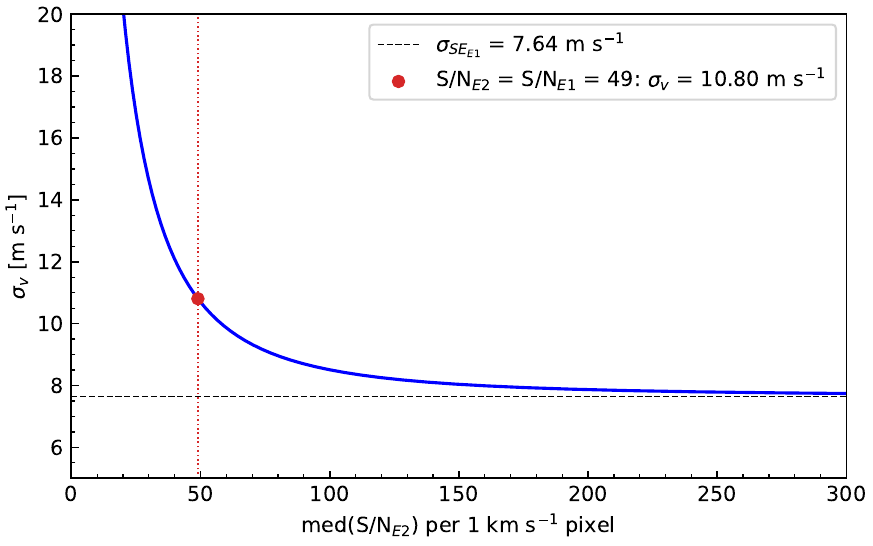}
    \caption{Uncertainty in the velocity shift measurement $\sigma_v$ as a function of the median S/N of a hypothetical second epoch spectrum, $\mathrm{S/N}_{E2}$, computed analytically from the measured first epoch single-epoch velocity uncertainty $\sigma_{SE,1} = 7.64~\ms$. The black dashed line marks the asymptotic limit imposed by the first epoch, regardless of how much S/N is invested in future observations, $\sigma_v$ can never improve beyond $\sigma_{SE,1} = 7.64~\ms$. The red point marks the symmetric case where $\mathrm{S/N}_{E2} = \mathrm{S/N}_{E1} = 49$, yielding $\sigma_v = 10.80~\ms$.}
    \label{fig:sigma_v_SN2}
\end{figure}

The relationship between measurement uncertainty and the S/N of the second epoch is shown in Fig.~\ref{fig:sigma_v_SN2}.
For $\mathrm{S/N}_{E2} \ll 49$, the uncertainty in the velocity shift measurement rises steeply as $\mathrm{S/N}_{E2}^{-1}$, dominated by the noise of the second epoch.
For the symmetric case $\mathrm{S/N}_{E2} = \mathrm{S/N}_{E1} = 49$, we obtain $\sigma_v = \sqrt{2} \times 7.64 = 10.80~\ms$. For $\mathrm{S/N}_{E2} \gg 49$, the uncertainty in the velocity shift measurement asymptotically approaches $\sigma_{SE_{E1}} = 7.64~\ms$, meaning that in a two-epoch experiment the first epoch ultimately sets a lower limit on the achievable precision regardless of the S/N invested in the second epoch. 
However, this limitation is specific to the two-epoch case and, with additional observation epochs, this asymptotic floor is lifted.
In the general multi-epoch case, the optimal observing strategy is to concentrate the available exposure time near the beginning and the end of the experiment duration, splitting the total exposure equally between these two epochs, rather than distributing it uniformly across the full duration of the experiment.

\section{Internal consistency test: splitting the first observation epoch}
\label{sect:consistency_test}

Having established the single-epoch velocity uncertainty $\sigma_{SE}$ of the first epoch in Sect.~\ref{sect:vel_unc} and compared it with theoretical expectations in Sect.~\ref{sect:theo_pred}, we now perform an internal consistency test by splitting the observational epoch into two independent subsets.
This allows us to verify that the measured velocity shifts behave as expected for data with similar S/N and identical instrumental conditions, the single-epoch velocity uncertainties scale correctly with S/N according to the renormalised Eq.~\ref{eq:vel_uncertainty_liske} and that the wavelength calibration and continuum placement uncertainties are subdominant compared to photon noise.

\subsection{Data Independence and Reduction}
We divided the nine exposures of the first epoch into two independent subsets, one containing the first four observations (OB$1$-OB$4$) and the other containing the remaining five observations (OB$5$-OB$9$).
Each of the nine individual exposures was independently reduced by the ESPRESSO data reduction software, including independent wavelength calibration using LFC frames and the FP etalon, as it was described in Sect.~\ref{sect:data}.
The exposures were then combined within each subset following the procedure also described in Sect.~\ref{sect:data}.

However, it is important to note that the continuum normalisation was performed on the full combined nine-exposure spectrum and then applied consistently to both subsets. This means that continuum placement uncertainties do not contribute independently to the two subsets, and any measured velocity difference between them reflects primarily photon noise rather than systematics from continuum fitting.

Both subsets have similar median S/N$\sim35$ per $1~\kms$ pixel at the continuum level, making them suitable for an internal validation test.

\subsection{Measured Velocity Shifts and Uncertainties}

Each subset was independently compared to the same template constructed in Sect.~\ref{sect:model} using the $\chi^2$ minimisation procedure described in Sect.~\ref{sect:vel_unc}. This yielded the following results:
\begin{itemize}
    \item Subset 1 (OB1-OB4): $\delta v_1 = (9.60 \pm 10.79)~\ms$
    \item Subset 2 (OB5-OB9): $\delta v_2 = (6.00 \pm 10.81)~\ms$
    \item Velocity shift: $\Delta v = \delta v_2 - \delta v_1 = (-3.60 \pm 15.27)~\ms$
\end{itemize}

\subsection{Comparison with theoretical expectations}

We now compare these measurements with the expectations based on the renormalised Eq.~\ref{eq:vel_uncertainty_liske}, using the measured value $\sigma_{SE} = 7.64~\ms$ at S/N $= 49$ as the normalisation.

Given that both subsets have S/N$\sim35$, and using the scaling $\sigma_{SE} \propto \mathrm{S/N}^{-1}$, we expect
\begin{equation}
    \sigma_{SE}(\mathrm{S/N} = 35) = 7.64 \times \frac{49}{35} = 10.69~\ms.
\end{equation}

The measured values of $10.79~\ms$ and $10.81~\ms$ are in excellent agreement with this expectation, differing by only $\sim1\%$. This confirms that $\sigma_{SE}$ scales correctly with S/N as predicted.

For a two-epoch measurement with both subsets having similar S/N, the expected uncertainty in the velocity shift is
\begin{equation}
    \sigma_v = \sigma_{SE} \times \sqrt{2} = 10.69 \times \sqrt{2} = 15.12~\ms.
\end{equation}

The measured uncertainty of $15.27~\ms$ agrees with this theoretical prediction to within $1\%$ of difference (difference of $0.15~\ms$). The measured velocity shift itself $\Delta v = -3.60~\ms$ is consistent with zero within $0.24\sigma$, as expected for two independent realisations of the same underlying spectrum with no true velocity shift between them.

\subsection{Validation of the SG filter-based template}

This internal consistency test provides strong evidence for the robustness of our methodology.
The single-epoch velocity uncertainties derived using the SG filter-based template method scale correctly with S/N according to the expected $\mathrm{S/N}^{-1}$ relationship when normalised by the measured value from the full epoch. The agreement between the predicted and measured values is within $\sim1\%$ of difference, confirming that the photon-noise scaling behaviour is preserved in our approach.

The measured velocity shifts are statistically consistent with zero, as expected for two independent subsets drawn from the same observational epoch with no true cosmological or instrumental drift between them. The velocity shift of $\Delta v = -3.60~\ms$ corresponds to only $0.24\sigma$, well within the expected statistical fluctuations.

The excellent agreement between measured uncertainties and the theoretical prediction based on photon-noise scaling demonstrates that wavelength calibration are subdominant compared to photon noise at the current S/N levels.
The wavelength calibration was performed independently for each individual exposure using LFC and FP frames, so this test constitutes a genuine validation of its precision. In contrast, the continuum normalisation was performed once on the full combined spectrum and applied consistently to both subsets, so this test does not probe continuum placement uncertainties. The agreement between the two subsets therefore only demonstrates that the quasar's continuum did not change significantly between the observations that went into each subset, which is expected given that both were obtained within the same observation epoch.
The fact that the measured uncertainties match the photon-noise predictions to $\sim1\%$ of difference indicates that wavelength calibration systematics contribute negligibly to the error budget at this precision level.

Finally, the $\chi^2$-based uncertainty estimation procedure described in Sect.~\ref{sect:vel_unc} yields reliable and statistically consistent results across different S/N regimes. The agreement between the theoretical prediction ($\sigma_v = 15.12~\ms$), the uncertainty propagated from the individual subset measurements ($\sigma_v = \sqrt{10.79^2 + 10.81^2} = 15.28~\ms$), and the directly measured value from the velocity shift $\chi^2$ curve ($\sigma_v = 15.27~\ms$) validates both the uncertainty estimation method and the underlying assumption that the measurement is photon-noise limited.

These findings confirm that the inferred single-epoch velocity uncertainty $\sigma_{SE} = 7.64~\ms$ provides a reliable and robust benchmark for forecasting the performance of future multi-epoch observations of SB1.

\section{Re-analysis of SB2 with the SG filter-based template}\label{sect:SB2analysis}

\subsection{Comparison of SB1 and SB2 Analysis Methods}\label{subsec:methods_comp}
The already analysed \lya forest of SB2 (the J052915.80-435152.0 quasar - Paper I) and the current analysis of SB1 allow us to probe different lines of sight across the intergalactic medium (IGM), testing the robustness of the method against possible astrophysical contaminants.For SB2, a single high S/N template was constructed from the first observation epoch. Both the first and second epochs were then compared directly to this template to estimate the velocity shift, avoiding the need to create separate templates for each epoch.
These two QSOs within the ESPRESSO Redshift Drift Experiment, as described in Sect. \ref{sect:target}, are located in opposite directions of the sky and have comparable magnitudes.
In SB1's line of sight, $24$ metallic absorption systems were detected up to redshift $z = 3.897$, the redshift at which the QSO is located.
Meanwhile, the SB2 analysis revealed $27$ metallic absorption systems in its line of sight, up to redshift $z = 3.962$.
The atomic species detected are similar in both analyses, except for the presence of N~\textsc{ii} and N~\textsc{iii} in the SB1 line of sight and Mg~\textsc{i} and Fe~\textsc{iii} in the SB2 line of sight.

The approach used for SB1 differs from the two approaches employed in the analysis of SB2.
This difference allows us to assess the robustness of our measurements, test the reliability of the different analysis methods and identify the most suitable methods for future redshift drift studies.
The \lya forest of SB1 was analysed using an adapted SG filter, which provides a simple and robust approach against local noise.
SG filters have been shown to be effective in detecting weak signals in astrophysical data \citep{SavitzkyGolay, Candan2014, Yi2023}.
For SB1, only one observation epoch is available. From this epoch, a single high S/N template was constructed. All simulated or future second-epoch spectra will then be compared directly with this template to estimate the velocity shift $\Delta v$. This avoids the need to construct a second epoch template and eliminates template-to-template differences, providing a stable framework for redshift drift measurements.

The \lya forest of SB2 was analysed using two different methods in Paper I.
The pixel-by-pixel method, adapted from radial velocity (RV) measurement in exoplanet searches \citep{Bouchy2001, Liske2008}, is a simple and straightforward method that estimates $\Delta v$ by directly comparing the fluxes at each pixel of the spectrum between the two observational epochs. Like any photon-noise limited method, it is sensitive to spectral defects such as non-removed cosmic rays and sky emission lines and requires precise masking of metals and outlier pixels.
The other method applied, the model-ensemble method, uses mock spectra to calibrate a spline-based modelling procedure that produces an ensemble of realisations of the absorption model, taking into account the variability between models to adjust the pixel weights according to their local uncertainty.
Additionally, this method requires a higher computational cost but is less sensitive to outlier pixels and masking choices than the former method.

In terms of their dependence on the knowledge of the physics of the underlying IGM, the three methods analysed have different levels of sensitivity.
The pixel-by-pixel method does not depend on any physics behind it since it relies on a direct comparison of fluxes in each pixel between two observation epochs, without imposing any assumptions about the shape of the absorption lines. 
The SG filter-based method, on the other hand, performs a local smoothing of the data by means of simple polynomial fits. Although it involves mathematical fitting, it is not anchored in detailed physical assumptions, resulting in a low dependence on physical models.
Meanwhile, the model-ensemble method, which relies on splines calibrated with mock spectra, shows the greatest dependence on existing knowledge of the intergalactic environment and underlying physics, as it uses simulations that reproduce the conditions of the IGM to adjust the model and assign pixel weights based on local uncertainties.
These simulations involve assumptions about the structure and composition of the universe, making the method more sensitive to the choices made in the modelling.

In addition to the differences in the methods applied, the median S/N of the observation epochs is also not directly comparable between SB1 and SB2.
In the case of SB1, only one observation epoch is available, with a median S/N$\sim49$ per $1~\kms$ pixel at the continuum, roughly half the median S/N reached in the combined spectrum of SB2 observations, i.e. the combined spectrum of the two observation epochs.
The two SB2 epochs are separated by $\Delta t=0.875~\rm yr$, with a median S/N $\sim47$ and $\sim73$ per $1~\kms$ pixel at the continuum for the first and second epoch, respectively.

\subsection{Application of the SG filter-based method to SB2 observations}\label{subsec:SB2_sigmav}

To assess the robustness and general applicability of the SG filter-based method developed for SB1 \lya forest, we applied it to the observational data of SB2 (QSO J052915.80-435152.0), which was analysed in Paper I using two independent methods: the pixel-by-pixel approach and the model-ensemble method.
This independent test allows us to evaluate the consistency of our method in both single-epoch analyses (through $\sigma_{SE}$) and direct velocity shift measurements between two epochs ($\Delta v$).

Following the SG filter-based procedure described in Sect.~\ref{sect:model}, we constructed a high S/N template from the first SB2 observation epoch.
We set a second-degree polynomial to fit the data, consistent with the approach adopted for SB1, and determined the optimal window size by minimising the absolute difference between the standard deviation of the normalised residuals and unity.
This condition was fulfilled with a window size of $17$ bins, slightly larger than the $15$ bins used for SB1.
This difference results from the different noise characteristics and flux structure between the two QSO spectra, which naturally affect the optimal filter size needed to meet the criterion.

Both the first and second epochs were then compared directly to this template to estimate the velocity shift.
Following the same $\chi^2$ minimisation procedure used for SB1 in Sect.~\ref{sect:vel_unc}, we applied a shift to the template over the range of $-300$ to $300~\mathrm{m ~s^{-1}}$, interpolated the shifted template using cubic splines, and computed the $\chi^2$ at each velocity step.
By identifying the minimum of the $\chi^2$ curves and applying the $\chi^2_{\mathrm{min}}+1$ criterion, we determined the single-epoch velocity uncertainty for each SB2 epoch individually.

The single-epoch velocity uncertainties obtained were $\sigma_{SE1} =6.08~\mathrm{m ~s^{-1}}$ for the first epoch and $\sigma_{SE2} =3.93~\mathrm{m ~s^{-1}}$ for the second.
These values reflect the different median S/N in the two epochs and are consistent with the photon-noise scaling relationship $\sigma_{SE} \propto \mathrm{S/N}^{-1}$.
Measuring the velocity shift between each epoch and the template, we obtained $\delta v_1 = (-3.60\pm6.08)~\mathrm{m ~s^{-1}}$ and $\delta v_2 = (-4.20\pm3.93)~\mathrm{m ~s^{-1}}$, corresponding to the first and second observation epochs, respectively.
The velocity shift between the two epochs is $\Delta v = \delta v_2 - \delta v_1 = (-0.60\pm 7.24)~\mathrm{m ~s^{-1}}$, fully consistent with zero and entirely compatible with the expected uncertainty computed from $\sigma_{SE}$.
This result is statistically consistent with the velocity shift measurements reported in Paper I: $\Delta v = -2.67 \pm 6.64~\mathrm{m ~s^{-1}}$ from the pixel-by-pixel method and $\Delta v = -1.25^{+4.44}_{-4.46}~\mathrm{m ~s^{-1}}$ from the model-ensemble method.
The three independent velocity shift estimates are mutually consistent. However, we note that the associated uncertainties differ across the three methods, further discussed in Sect.~\ref{sect:discussion}.

The median S/N values of SB1 and the first epoch of SB2 are very similar ($\sim49$ and $\sim47$, respectively).
However, the two sightlines probe independent \lya forests with different absorption structures, flux distributions, and metal-polluted regions.
This naturally leads to different single-epoch velocity uncertainties: SB1 yields $\sigma_{SE} = 7.64~\ms$ while SB2 achieves $\sigma_{SE} = 6.08~\ms$ for comparable S/N.
This $\sim25\%$ difference reflects intrinsic sightline-to-sightline variation, as anticipated by \citet{Liske2008}, and highlights the role of cosmic variance in determining the achievable precision for a given target.

To provide a S/N-independent metric for comparing different sightlines, we define
\begin{equation}
   \sigma_{100} =  \sigma_{SE} \times \left(\frac{\mathrm{S/N}}{100}\right),
\end{equation}
which normalises the single-epoch velocity uncertainty to a common S/N of 100.
Applying this to our data gives $\sigma^{\rm SB1}_{100}\sim 3.74~\mathrm{m~s^{-1}}$ for SB1 and $\sigma^{\rm SB2}_{100}\sim 2.86~\mathrm{m~s^{-1}}$ for SB2.
This metric quantifies the velocity information per unit S/N for each sightline and can be directly applied to other targets in the Golden Sample to optimise target selection for future multi-epoch experiments.
For practical target selection, the achievable S/N per unit telescope time must also be considered, which depends on the quasar brightness and observing conditions.
Such information is critical for forecasting the achievable precision of the redshift drift measurement with upcoming instruments like ANDES at the ELT.

The application of the SG filter-based template method to two independent quasars, yielding results consistent with both previous analyses (Paper I) and theoretical expectations (Sect.~\ref{sect:theo_pred}), validates the methodology and confirms that it provides a robust framework for future redshift drift experiments.

\section{Results and discussion}\label{sect:discussion}

The ESPRESSO Redshift Drift Experiment seeks to assess the feasibility of measuring redshift drift using \lya forest spectra of super-bright QSOs, based on the highest quality data available before the commissioning of ANDES at the ELT.
Following the analysis of the two SB2 observation epochs in Paper I, in this work we present the analysis of the first observation epoch of SB1, the QSO J$212540.96$-$171951.32$, as well as a re-analysis of SB2, QSO J$052915.80$-$435152.0$, using the SG filter-based template method develop in this study.

We constructed a template of the \lya forest of SB1 in order to estimate the single-epoch velocity uncertainty in the first observation epoch.
For this purpose, and after removing the metallic absorption systems identified in the line of sight, we built a template of the first epoch spectrum using a combination of a Monte Carlo analysis with an adaptation of the Savitzky-Golay filter.
We shifted our template within the range of $-300$ to $300~\mathrm{m ~s^{-1}}$ and, by using the $\chi^2$ statistic between the template and the real data together with the $\chi^2_{\mathrm{min}}+1$ criterion, we were able to estimate the single-epoch velocity uncertainty.
This approach yielded a shift between the observational data and the template that is consistent with zero, as expected, and a corresponding single-epoch velocity uncertainty of $\sigma_{SE} =7.64~\mathrm{m ~s^{-1}}$.

We derived the expected uncertainty in the velocity shift measurement for any future two-epoch combination with SB1 as a function of the S/N of a hypothetical second epoch.
Since $\sigma_{SE}$ scales as $\mathrm{S/N}^{-1}$ in the photon-noise dominated regime, the measured value $\sigma_{SE} = 7.64~\ms$ from the first epoch provides the normalisation needed to forecast the achievable precision for any future observation.
This analytical approach demonstrates that the first epoch ultimately sets a lower limit of $7.64~\ms$ on the achievable uncertainty, regardless of the S/N invested in future observations.
For the symmetric case where both epochs have S/N$\sim49$, we expect $\sigma_v = 10.80~\ms$.

We validated our methodology through an internal consistency test, splitting the first epoch into two independent subsets with S/N$\sim35$ each.
The measured single-epoch velocity uncertainties ($10.79~\ms$ and $10.81~\ms$) agree with the photon-noise expectation to within $\sim1\%$ of difference, and the velocity shift between the subsets ($\Delta v = -3.60 \pm 15.27~\ms$) is consistent with zero at the $0.24\sigma$ level.
This supports the conclusion that wavelength calibration uncertainties are subdominant compared to photon noise at the current precision level. However, since the continuum normalisation was applied consistently to both subsets, this test does not probe continuum placement uncertainties.

Additionally, we applied our SG filter-based template method to the \lya forest of SB2.
Constructing a single template from the first epoch and comparing both epochs to this reference, we obtained single-epoch velocity uncertainties of $\sigma_{SE1} =6.08~\mathrm{m ~s^{-1}}$ and $\sigma_{SE2} =3.93~\mathrm{m ~s^{-1}}$, yielding a final velocity shift $\Delta v = (-0.60\pm 7.24)~\mathrm{m ~s^{-1}}$.
This result is statistically consistent with the values reported in Paper I ($\Delta v = -2.67 \pm 6.64~\mathrm{m ~s^{-1}}$ and $\Delta v = -1.25^{+4.44}_{-4.46}~\mathrm{m ~s^{-1}}$).
The differences between the quoted uncertainties reflect the different methodologies used to estimate the velocity shift and its uncertainty from the same SB2 data (Sect.~\ref{sect:vel_unc}).

Although the median S/N of SB1 and the first epoch of SB2 are very similar, the two sightlines probe independent \lya forests with slightly different absorption structures and flux distributions.
Converting the $\sigma_{SE}$ curves to linear scale and comparing them directly, we find that SB1 constrains the velocity shift with an uncertainty approximately $25\%$ larger than SB2. This difference is intrinsic to the sightlines and independent of S/N, highlighting the role of cosmic variance along the two sightlines.
To provide a S/N-independent metric, we defined the metric
$\sigma_{100} =  \sigma_{SE} \times \left(\frac{\mathrm{S/N}}{100}\right)$,
which normalizes the single-epoch velocity uncertainty to a common S/N of 100. 
Applying this to our data gives $\sigma^{\rm SB1}_{100}\sim 3.74~\mathrm{m~s^{-1}}$ for SB1, $\sigma^{\rm SB2}_{100}\sim 2.86~\mathrm{m~s^{-1}}$ for SB2.
This metric can be directly applied to other targets in the Golden Sample, providing a straightforward comparison of how well each sightline is expected to perform in future multi-epoch experiments.
Such information is critical for optimizing target selection and forecasting the achievable precision of the redshift drift measurement with upcoming instruments like ANDES at the ELT.
We note that this metric quantifies the velocity information per unit S/N for each sightline. For target selection, the achievable S/N per unit telescope time must also be considered, which depends on the quasar brightness and observing conditions.

Once all the observations are complete, we plan to perform a joint analysis of the SB1 and SB2 spectra to perform the redshift drift measurement, taking advantage of the fact that analysing two quasars, well separated on the sky, will reduce line-of-sight dependent systematic effects.
Although the detailed methodology for the joint analysis is reserved for future work, the results presented here already demonstrate the general feasibility of the ESPRESSO Redshift Drift Experiment and its consistency with photon-noise expectations.
The validated SG filter-based template method, combined with the demonstrated precision of $\sigma_v <10~\mathrm{m ~s^{-1}}$ achievable with current ESPRESSO data, provides a solid foundation for continued observations and improved analysis techniques to ultimately detect the cosmological redshift drift signal and test our understanding of the Universe's expansion history.

\begin{acknowledgements}

The observations were carried out under the European Southern Observatory (ESO) Guaranteed Time Observations programmes 111.251D and 113.26FY by the ESPRESSO Consortium.
This work was financed by Portuguese funds through FCT (Funda\c c\~ao para a Ci\^encia e a Tecnologia) in the framework of the project 2022.04048.PTDC (Phi in the Sky, DOI 10.54499/2022.04048.PTDC).
CMJM acknowledges the supported from FCT - Fundação para a Ciência e Tecnologia, I.P. by project reference 2023.03984.BD and DOI identifier https://doi.org/10.54499/2023.03984.BD.
The INAF authors acknowledge financial support of the Italian Ministry of Education, University, and Research with PRIN 201278X4FL and the "Progetti Premiali" funding scheme.
AG, SC, AT, VDO, GC, and MP acknowledge the support of the INAF GO/GTO Grant 2023 ``Finding the Brightest Cosmic Beacons in the Universe with QUBRICS'' (PI Grazian).
CJM acknowledges FCT and POCH/FSE (EC) support through Investigador FCT Contract 2021.01214.CEECIND/CP1658/CT0001 (DOI 10.54499/2021.01214.CEECIND/CP1658/CT0001).
TAS acknowledges the financial contribution from the European Union - Next Generation EU RRF M4C2 1.1 PRIN MUR 2022 project 2022CERJ49 (ESPLORA).
MTM acknowledges the support of the Australian Research Council through Future Fellowship grant FT180100194 and through the Australian Research Council Centre of Excellence in Optical Microcombs for Breakthrough Science (project number CE230100006) funded by the Australian Government.
The work of KB is supported by NOIRLab, which is managed by the Association of Universities for Research in Astronomy (AURA) under a cooperative agreement with the U.S. National Science Foundation.
ASM and JIGH acknowledge financial support from the Spanish Ministry of Science, Innovation and Universities (MICIU) projects PID2020-117493GB-I00 and PID2023-149982NB-I00.
FPE would like to acknowledge the Swiss National Science Foundation (SNSF) for supporting research with ESPRESSO through the SNSF grants nr. 140649, 152721, 166227, 184618 and 215190. The ESPRESSO Instrument Project was partially funded through SNSF’s FLARE Programme for large infrastructures.
NCS is co-funded by the European Union (ERC, FIERCE, 101052347). Views and opinions expressed are however those of the author(s) only and do not necessarily reflect those of the European Union or the European Research Council. Neither the European Union nor the granting authority can be held responsible for them. This work was supported by FCT - Fundação para a Ciência e a Tecnologia through national funds by these grants: UIDB/04434/2020 DOI: 10.54499/UIDB/04434/2020, UIDP/04434/2020 DOI: 10.54499/UIDP/04434/2020.
\end{acknowledgements}

\bibliographystyle{aa}
\bibliography{aa56649-25}

\begin{appendix}

\onecolumn

\section{QSO J212540.96-171951.32's Lyman-$\alpha$ forest}

\begin{figure}[h]
    \centering
    \includegraphics[width=\linewidth,height=0.85\textheight,keepaspectratio]{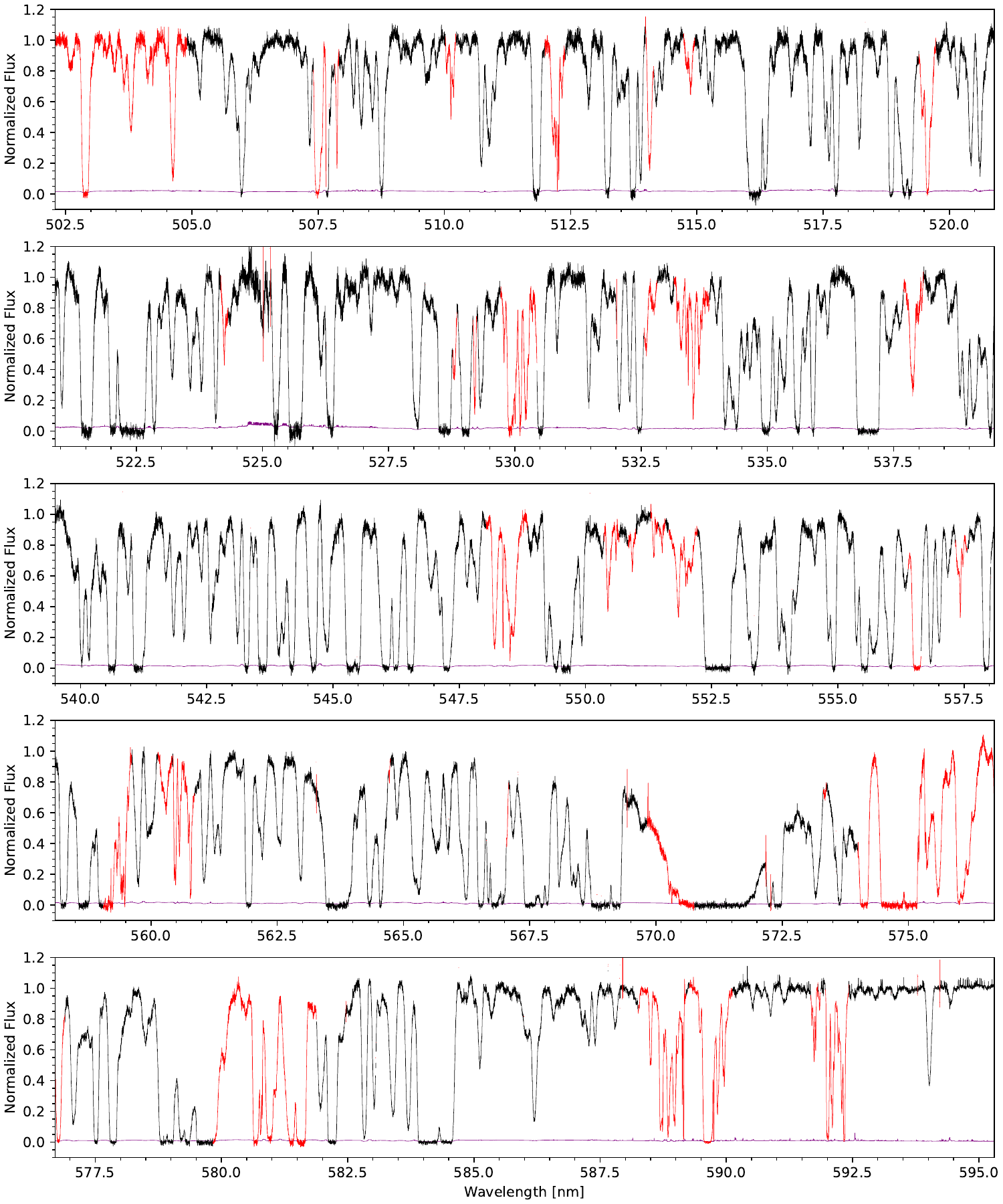}
    \caption{Normalized transmitted flux of the \lya forest in the SB1 combined spectrum as function of wavelength. The spectrum is shown in six panels covering the full spectral range from 502.29 to 595.31 nm. The red solid line indicate spectral regions masked due to metal absorption or bad pixels. The purple solid line depict the flux uncertainties.}
    \label{fig:LymanFull}
\end{figure}

\newpage

\section{Identified metal absorption lines}
\begin{longtable}{ll c l l c c}
	\caption{Voigt fit parameters derived from all detected metal transitions at $\lambda > 595.31~\mathrm{nm}$.}\\
    \label{tab:metal_listright}\\
	\toprule
 \multicolumn{1}{c}{Metal transition} &  \multicolumn{1}{c}{$z$} & \multicolumn{1}{c}{$\sigma_z$} & \multicolumn{1}{c}{logN} & \multicolumn{1}{c}{$\sigma_{\text{logN}}$} & \multicolumn{1}{c}{b} & \multicolumn{1}{c}{$\sigma_{\text{b}}$} \\
 &  & [$1\times10^{-5}$] & \multicolumn{1}{c}{[cm$^{-2}$]} & \multicolumn{1}{c}{[cm$^{-2}$]} & \multicolumn{1}{c}{[km s$^{-1}$]} & \multicolumn{1}{c}{[km s$^{-1}$]} \\
        \midrule
	\endfirsthead
	\caption{Voigt fit parameters derived from all detected metal transitions at $\lambda > 595.31~\mathrm{nm}$.}\\
	\toprule
 \multicolumn{1}{c}{Ion} &  \multicolumn{1}{c}{z} & \multicolumn{1}{c}{$\sigma_z$} & \multicolumn{1}{c}{logN} & \multicolumn{1}{c}{$\sigma_{\text{logN}}$} & \multicolumn{1}{c}{b} & \multicolumn{1}{c}{$\sigma_{\text{b}}$} \\
 &  & [$1\times10^{-5}$] & \multicolumn{1}{c}{[cm$^{-2}$]} & \multicolumn{1}{c}{[cm$^{-2}$]} & \multicolumn{1}{c}{[km s$^{-1}$]} & \multicolumn{1}{c}{[km s$^{-1}$]} \\
    \midrule
	\endhead
	\midrule 
	\multicolumn{7}{r}{\footnotesize\itshape Continue on the next page}
	\endfoot
	\bottomrule
	\endlastfoot

Al \textsc{ii} 1670        & 2.802790 & 1.56 & 11.617 & 0.037 & 18.280 & 1.758 \\
Al \textsc{iii} 1854, 1862 & 2.802790 & 1.56 & 11.521 & 0.098 & 18.280 & 1.758 \\
Al \textsc{ii} 1670        & 2.803430 & 0.59 & 11.691 & 0.027 & 12.083 & 0.904 \\
Al \textsc{iii} 1854, 1862 & 2.803443 & 0.59 & 11.874 & 0.039 &  9.280 & 1.020 \\
Al \textsc{ii} 1670        & 2.803823 & 1.44 & 11.210 & 0.081 &  8.022 & 1.784 \\
Al \textsc{iii} 1854, 1862 & 2.804116 & 0.30 & 11.973 & 0.031 &  8.266 & 0.723 \\
Al \textsc{ii} 1670        & 2.804116 & 0.24 & 12.451 & 0.012 &  8.143 & 0.207 \\
Al \textsc{iii} 1854, 1862 & 2.804303 & 0.24 & 11.772 & 0.038 &  5.282 & 0.229 \\
Al \textsc{ii} 1670        & 2.804303 & 0.21 & 12.285 & 0.017 &  5.614 & 0.206 \\
Al \textsc{ii} 1670        & 2.804518 & 0.60 & 11.619 & 0.056 &  5.786 & 0.716 \\
Al \textsc{ii} 1670        & 2.804679 & 1.20 & 11.335 & 0.100 &  6.204 & 1.235 \\
Al \textsc{ii} 1670        & 2.805076 & 1.28 & 11.561 & 0.040 & 14.216 & 1.645 \\
Al \textsc{ii} 1670        & 2.805512 & 3.57 & 11.625 & 0.132 & 12.005 & 2.381 \\
Al \textsc{iii} 1854, 1862 & 2.805633 & 0.25 & 11.261 & 0.108 &  5.319 & 1.628 \\
Al \textsc{ii} 1670        & 2.805633 & 0.22 & 11.837 & 0.071 &  5.297 & 0.442 \\
C \textsc{iv} 1548, 1550   & 2.868335 & 0.43 & 12.194 & 0.022 &  7.973 & 0.481 \\
C \textsc{iv} 1548, 1550   & 2.870064 & 0.53 & 12.387 & 0.019 & 11.493 & 0.583 \\
C \textsc{iv} 1548, 1550   & 3.065879 & 0.28 & 12.574 & 0.017 &  5.970 & 0.276 \\
C \textsc{iv} 1548, 1550   & 3.066532 & 2.22 & 12.954 & 0.046 & 19.205 & 1.605 \\
C \textsc{iv} 1548, 1550   & 3.066902 & 1.30 & 12.800 & 0.076 & 13.631 & 1.567 \\
C \textsc{iv} 1548, 1550   & 3.067290 & 3.92 & 12.116 & 0.121 & 12.735 & 3.530 \\
C \textsc{iv} 1548, 1550   & 3.105452 & 2.00 & 12.841 & 0.089 & 10.326 & 1.467 \\
C \textsc{iv} 1548, 1550   & 3.105722 & 3.69 & 12.704 & 0.123 & 12.107 & 2.855 \\
C \textsc{iv} 1548, 1550   & 3.221738 & 1.25 & 12.687 & 0.028 & 17.062 & 1.259 \\
C \textsc{iv} 1548, 1550   & 3.245282 & 1.89 & 11.986 & 0.232 &  7.019 & 2.576 \\
Si \textsc{iv} 1393,1402   & 3.245310 & 0.34 & 12.315 & 0.015 &  8.766 & 0.359 \\
Si \textsc{iv} 1393,1402   & 3.245613 & 0.15 & 12.688 & 0.008 &  8.416 & 0.189 \\
C \textsc{iv} 1548, 1550   & 3.245618 & 0.80 & 12.350 & 0.114 &  6.366 & 1.107 \\
C \textsc{iv} 1548, 1550   & 3.245763 & 2.23 & 13.163 & 0.035 & 25.907 & 1.728 \\
Si \textsc{iv} 1393,1402   & 3.245852 & 0.13 & 12.373 & 0.010 &  4.993 & 0.129 \\
C \textsc{iv} 1548, 1550   & 3.246392 & 0.83 & 12.633 & 0.034 & 11.074 & 0.799 \\
Si \textsc{iv} 1393,1402   & 3.246403 & 0.33 & 12.117 & 0.015 &  8.034 & 0.328 \\
C \textsc{iv} 1548, 1550   & 3.297241 & 1.34 & 12.649 & 0.022 & 23.382 & 1.518 \\
C \textsc{iv} 1548, 1550   & 3.298259 & 0.55 & 12.658 & 0.021 &  9.704 & 0.538 \\
C \textsc{iv} 1548, 1550   & 3.323476 & 1.90 & 12.452 & 0.053 & 14.704 & 1.738 \\
C \textsc{iv} 1548, 1550   & 3.324024 & 2.94 & 12.455 & 0.062 & 20.183 & 3.381 \\
C \textsc{iv} 1548, 1550   & 3.351399 & 0.55 & 12.891 & 0.011 & 18.141 & 0.533 \\
C \textsc{iv} 1548, 1550   & 3.352306 & 0.58 & 12.566 & 0.021 & 10.840 & 0.602 \\
C \textsc{iv} 1548, 1550   & 3.352625 & 1.70 & 11.620 & 0.130 &  5.150 & 1.753 \\
C \textsc{iv} 1548, 1550   & 3.363823 & 1.65 & 12.173 & 0.044 & 13.598 & 1.611 \\
C \textsc{iv} 1548, 1550   & 3.416008 & 1.61 & 12.173 & 0.041 & 14.049 & 1.569 \\
C \textsc{iv} 1548, 1550   & 3.417448 & 1.25 & 12.389 & 0.032 & 14.909 & 1.262 \\
C \textsc{iv} 1548, 1550   & 3.418012 & 0.76 & 11.900 & 0.105 &  4.910 & 0.972 \\
C \textsc{iv} 1548, 1550   & 3.418247 & 1.01 & 12.990 & 0.015 & 23.379 & 0.746 \\
C \textsc{iv} 1548, 1550   & 3.495768 & 0.86 & 12.461 & 0.022 & 13.710 & 0.814 \\
C \textsc{iv} 1548, 1550   & 3.545080 & 0.11 & 13.382 & 0.024 &  5.348 & 0.170 \\
Si \textsc{iv} 1393,1402   & 3.545089 & 0.07 & 12.852 & 0.005 &  5.059 & 0.061 \\
Si \textsc{iii} 1206       & 3.545096 & 0.75 & 12.448 & 0.129 &  3.611 & 1.446 \\
C \textsc{ii} 1334         & 3.545096 & 0.59 & 12.329 & 0.037 &  5.522 & 0.564 \\
C \textsc{iv} 1548, 1550   & 3.545106 & 0.67 & 13.255 & 0.026 & 13.965 & 0.835 \\
Si \textsc{iv} 1393,1402   & 3.545627 & 1.11 & 11.999 & 0.067 &  5.825 & 0.795 \\
C \textsc{iv} 1548, 1550   & 3.545746 & 0.44 & 13.443 & 0.010 & 18.641 & 0.938 \\
C \textsc{iv} 1548, 1550   & 3.545765 & 0.18 & 12.886 & 0.033 &  4.351 & 0.244 \\
Si \textsc{iv} 1393,1402   & 3.545777 & 0.48 & 12.223 & 0.044 &  4.923 & 0.385 \\
Si \textsc{iii} 1206       & 3.545777 & 6.31 & 12.199 & 0.565 & 12.658 & 12.773 \\
Si \textsc{iii} 1206       & 3.546052 & 7.48 & 11.993 & 0.681 &  6.421 & 8.049 \\
Si \textsc{iv} 1393,1402   & 3.546217 & 0.75 & 12.846 & 0.024 & 16.219 & 0.573 \\
Si \textsc{iv} 1393,1402   & 3.546234 & 0.23 & 12.642 & 0.164 &  3.203 & 0.414 \\
C \textsc{iv} 1548, 1550   & 3.546242 & 0.14 & 13.654 & 0.006 &  9.956 & 0.122 \\
C \textsc{ii} 1334         & 3.546247 & 1.28 & 12.365 & 0.040 & 11.197 & 1.192 \\
Si \textsc{iii} 1206       & 3.546282 & 2.58 & 12.470 & 0.307 &  4.339 & 2.813 \\
Si \textsc{iv} 1393,1402   & 3.546300 & 2.59 & 12.611 & 0.202 &  5.620 & 1.096 \\
C \textsc{iv} 1548, 1550   & 3.546826 & 1.59 & 12.769 & 0.027 & 20.865 & 1.617 \\
Si \textsc{iv} 1393,1402   & 3.546862 & 2.27 & 12.089 & 0.044 & 18.913 & 2.253 \\
C \textsc{iv} 1548, 1550   & 3.578202 & 1.04 & 12.349 & 0.030 & 11.778 & 0.961 \\
C \textsc{iv} 1548, 1550   & 3.594970 & 0.83 & 12.081 & 0.038 &  7.513 & 0.774 \\
C \textsc{iv} 1548, 1550   & 3.598660 & 0.93 & 12.821 & 0.015 & 21.379 & 0.864 \\
C \textsc{iv} 1548, 1550   & 3.635927 & 2.52 & 12.261 & 0.078 & 11.529 & 2.471 \\
Si \textsc{iv} 1393,1402   & 3.636147 & 5.27 & 12.239 & 0.078 & 23.644 & 4.224 \\
C \textsc{ii} 1334         & 3.636508 & 0.91 & 12.304 & 0.076 &  5.584 & 0.882 \\
C \textsc{iv} 1548, 1550   & 3.636569 & 0.49 & 13.275 & 0.013 & 17.519 & 0.670 \\
Si \textsc{iv} 1393,1402   & 3.636569 & 0.49 & 12.448 & 0.044 & 10.998 & 0.685 \\
Si \textsc{ii} 1304,1526   & 3.636772 & 0.74 & 12.038 & 0.144 &  3.612 & 0.978 \\
C \textsc{ii} 1334         & 3.636921 & 0.81 & 13.686 & 0.020 & 15.421 & 0.620 \\
Si \textsc{ii} 1304,1526   & 3.636922 & 0.26 & 12.232 & 0.070 &  2.792 & 0.447 \\
Fe \textsc{ii} 1608        & 3.636922 & 0.26 & 12.694 & 0.069 & 11.975 & 2.241 \\
C \textsc{ii} 1334         & 3.636922 & 0.26 & 12.411 & 0.086 &  2.519 & 0.482 \\
O \textsc{i} 1302          & 3.636922 & 0.00 & 13.510 & 0.035 & 10.929 & 0.491 \\
Al \textsc{ii} 1670        & 3.636922 & 0.26 & 11.457 & 0.041 &  9.326 & 1.059 \\
Si \textsc{iv} 1393,1402   & 3.637010 & 0.93 & 12.310 & 0.039 & 10.231 & 1.009 \\
C \textsc{iv} 1548, 1550   & 3.637010 & 0.93 & 12.734 & 0.051 & 10.231 & 1.009 \\
Si \textsc{ii} 1304,1526   & 3.637021 & 1.58 & 13.069 & 0.027 & 18.335 & 0.837 \\
O \textsc{i} 1302          & 3.637021 & 0.00 & 13.268 & 0.073 & 14.413 & 1.197 \\
C \textsc{ii} 1334         & 3.637178 & 0.21 & 13.430 & 0.030 &  6.956 & 0.237 \\
Si \textsc{ii} 1304,1526   & 3.637178 & 0.21 & 11.810 & 0.137 &  2.474 & 0.915 \\
Al \textsc{ii} 1670        & 3.637178 & 0.21 & 11.482 & 0.033 &  6.869 & 0.541 \\
Fe \textsc{ii} 1608        & 3.637178 & 0.21 & 12.206 & 0.159 &  6.293 & 2.286 \\
O \textsc{i} 1302          & 3.637202 & 0.72 & 12.149 & 0.165 &  1.697 & 0.938 \\
Si \textsc{iv} 1393,1402   & 3.637212 & 0.71 & 11.800 & 0.101 &  4.453 & 0.739 \\
C \textsc{iv} 1548, 1550   & 3.637212 & 0.71 & 11.517 & 0.530 &  4.453 & 0.739 \\
Si \textsc{iv} 1393,1402   & 3.637620 & 0.76 & 12.387 & 0.026 & 21.815 & 1.617 \\
C \textsc{iv} 1548, 1550   & 3.637620 & 0.76 & 13.262 & 0.014 & 20.410 & 0.717 \\
C \textsc{iv} 1548, 1550   & 3.638553 & 0.98 & 12.508 & 0.036 &  9.312 & 0.860 \\
C \textsc{iv} 1548, 1550   & 3.668037 & 0.76 & 12.242 & 0.034 &  7.587 & 0.709 \\
C \textsc{iv} 1548, 1550   & 3.668561 & 1.17 & 12.648 & 0.034 & 12.018 & 1.022 \\
C \textsc{iv} 1548, 1550   & 3.668885 & 1.39 & 12.332 & 0.066 &  8.720 & 1.164 \\
C \textsc{iv} 1548, 1550   & 3.669888 & 1.71 & 12.498 & 0.063 &  9.805 & 1.682 \\
C \textsc{iv} 1548, 1550   & 3.670264 & 0.13 & 13.006 & 0.014 &  6.479 & 0.224 \\
Si \textsc{iv} 1393,1402   & 3.670264 & 0.13 & 12.434 & 0.011 &  4.344 & 0.131 \\
Si \textsc{iv} 1393,1402   & 3.671057 & 0.36 & 11.905 & 0.043 &  8.247 & 0.988 \\
C \textsc{iv} 1548, 1550   & 3.671057 & 0.36 & 12.939 & 0.014 &  9.344 & 0.338 \\
C \textsc{iv} 1548, 1550   & 3.679037 & 0.16 & 13.594 & 0.016 &  5.157 & 0.155 \\
Si \textsc{iv} 1393,1402   & 3.679074 & 0.18 & 12.799 & 0.042 &  5.394 & 0.264 \\
Al \textsc{ii} 1670        & 3.679147 & 0.38 & 11.298 & 0.041 &  7.489 & 0.231 \\
C \textsc{ii} 1334         & 3.679147 & 0.38 & 13.049 & 0.012 &  7.489 & 0.346 \\
Si \textsc{iv} 1393,1402   & 3.679207 & 2.70 & 12.687 & 0.334 & 12.996 & 2.838 \\
C \textsc{iv} 1548, 1550   & 3.679225 & 0.40 & 13.817 & 0.007 & 19.291 & 0.217 \\
Si \textsc{iv} 1393,1402   & 3.679378 &11.51 & 12.721 & 0.275 & 20.022 & 2.876 \\
C \textsc{iv} 1548, 1550   & 3.680605 & 1.46 & 12.868 & 0.033 & 17.815 & 1.652 \\
Si \textsc{iv} 1393,1402   & 3.680605 & 1.46 & 11.734 & 0.073 & 17.815 & 1.652 \\
C \textsc{iv} 1548, 1550   & 3.681087 & 1.24 & 12.514 & 0.056 &  8.463 & 1.153 \\
C \textsc{ii} 1334         & 3.696790 & 1.34 & 13.776 & 0.186 &  7.021 & 0.546 \\
O \textsc{i} 1302          & 3.696790 & 0.64 & 13.802 & 0.048 &  6.855 & 0.314 \\
Fe \textsc{ii} 1608        & 3.696801 & 0.73 & 12.569 & 0.066 &  6.065 & 1.056 \\
Al \textsc{ii} 1670        & 3.696801 & 0.73 & 11.345 & 0.178 &  4.512 & 1.059 \\
Si \textsc{ii} 1260,1304,1526 & 3.696807 & 0.64 & 13.103 & 0.070 & 6.663 & 0.252 \\
Si \textsc{iv} 1393,1402   & 3.696867 & 1.54 & 11.979 & 0.051 & 10.962 & 1.458 \\
Al \textsc{ii} 1670        & 3.696916 & 1.99 & 11.856 & 0.105 & 14.090 & 1.261 \\
C \textsc{ii} 1334         & 3.696991 & 1.50 & 13.582 & 0.597 &  6.517 & 1.962 \\
Si \textsc{ii} 1260,1304,1526 & 3.697000 & 0.35 & 12.931 & 0.127 & 4.846 & 0.516 \\
O \textsc{i} 1302          & 3.697002 & 0.38 & 13.307 & 0.133 &  3.941 & 0.542 \\
Fe \textsc{ii} 1608        & 3.697005 & 0.61 & 12.720 & 0.047 &  6.088 & 0.754 \\ 
Al \textsc{ii} 1670        & 3.697005 & 0.61 & 11.316 & 0.190 &  4.308 & 1.078 \\
C \textsc{ii} 1334         & 3.697044 &27.42 & 13.502 & 1.052 & 11.978 & 6.868 \\
O \textsc{i} 1302          & 3.697046 & 2.05 & 13.888 & 0.072 & 11.173 & 0.779 \\
Si \textsc{ii} 1260,1304,1526 & 3.697053 & 9.10 & 12.780 & 0.321 & 11.528 & 2.974 \\
C \textsc{ii} 1334         & 3.697440 & 0.59 & 13.082 & 0.078 &  5.185 & 0.531 \\
Si \textsc{ii} 1260,1304,1526 & 3.697441 & 0.27 & 12.398 & 0.028 & 4.639 & 0.210 \\
O \textsc{i} 1302          & 3.697443 & 0.38 & 13.718 & 0.039 &  5.198 & 0.217 \\ 
Al \textsc{ii} 1670        & 3.697445 & 0.79 & 10.948 & 0.144 &  2.805 & 0.910 \\
Fe \textsc{ii} 1608        & 3.697601 & 2.62 & 12.635 & 0.066 & 13.427 & 2.362 \\
O \textsc{i} 1302          & 3.697604 & 0.44 & 13.889 & 0.047 &  7.328 & 0.528 \\
Si \textsc{ii} 1260,1304,1526 & 3.697631 & 0.18 & 12.906 & 0.012 & 7.215 & 0.230 \\
C \textsc{ii} 1334         & 3.697632 & 0.33 & 13.673 & 0.030 &  7.771 & 0.497 \\
Al \textsc{ii} 1670        & 3.697635 & 0.63 & 11.585 & 0.072 &  6.472 & 0.750 \\
Si \textsc{iv} 1393,1402   & 3.697794 & 0.74 & 12.542 & 0.021 & 23.994 & 1.242 \\
C \textsc{iv} 1548, 1550   & 3.697794 & 0.74 & 12.896 & 0.017 & 17.312 & 0.802 \\
Al \textsc{ii} 1670        & 3.697808 & 4.94 & 11.825 & 0.070 & 23.969 & 2.760 \\
O \textsc{i} 1302          & 3.697841 & 6.41 & 13.057 & 0.193 & 11.846 & 3.973 \\
C \textsc{ii} 1334         & 3.697889 & 0.93 & 13.291 & 0.070 &  9.342 & 1.185 \\
Si \textsc{ii} 1260,1304,1526 & 3.697897 & 0.45 & 12.477 & 0.020 & 8.737 & 0.417 \\
C \textsc{ii} 1334         & 3.698259 & 2.45 & 12.980 & 0.154 & 13.671 & 5.113 \\
Si \textsc{ii} 1260        & 3.698259 & 1.70 & 11.795 & 0.154 &  9.355 & 1.619 \\
Si \textsc{ii} 1260,1526   & 3.698539 & 0.30 & 11.927 & 0.073 &  5.306 & 0.440 \\
C \textsc{ii} 1334         & 3.698551 & 1.25 & 12.981 & 0.177 &  7.245 & 1.272 \\
Al \textsc{ii} 1670        & 3.698599 & 6.90 & 11.490 & 0.221 & 11.845 & 4.128 \\
C \textsc{ii} 1334         & 3.698788 & 1.43 & 13.258 & 0.082 & 10.849 & 1.986 \\
Si \textsc{ii} 1260,1304,1526 & 3.698801 & 3.50 & 12.552 & 0.127 & 22.439 & 5.260 \\
Al \textsc{ii} 1670        & 3.698868 & 3.16 & 11.394 & 0.123 &  8.872 & 2.347 \\
O \textsc{i} 1302          & 3.698883 & 0.31 & 13.726 & 0.016 &  6.348 & 0.297 \\
Si \textsc{ii} 1260,1304,1526 & 3.699109 & 0.18 & 12.539 & 0.025 & 6.601 & 0.226 \\
O \textsc{i} 1302          & 3.699115 & 0.62 & 13.286 & 0.039 &  5.394 & 0.584 \\
C \textsc{ii} 1334         & 3.699117 & 0.33 & 13.551 & 0.016 &  8.526 & 0.295 \\
Al \textsc{ii} 1670        & 3.699127 & 1.15 & 11.731 & 0.115 &  7.945 & 1.480 \\
C \textsc{iv} 1548, 1550   & 3.699314 & 0.89 & 12.972 & 0.022 & 31.108 & 1.682 \\
Si \textsc{iv} 1393,1402   & 3.699314 & 0.89 & 12.930 & 0.010 & 34.974 & 0.892 \\
Si \textsc{ii} 1260,1304,1526 & 3.699422 & 2.74 & 12.900 & 0.039 & 26.320 & 1.172 \\
Al \textsc{ii} 1670        & 3.699425 & 0.36 & 11.549 & 0.088 &  3.888 & 0.442 \\
Fe \textsc{ii} 1608        & 3.699425 & 0.36 & 12.576 & 0.046 &  2.702 & 0.307 \\
Si \textsc{ii} 1260,1304,1526 & 3.699440 & 0.27 & 12.997 & 0.022 & 3.777 & 0.138 \\
C \textsc{ii} 1334         & 3.699488 & 0.19 & 14.055 & 0.019 &  7.778 & 0.189 \\
O \textsc{i} 1302          & 3.699501 & 0.10 & 14.744 & 0.029 &  6.234 & 0.133 \\
Al \textsc{ii} 1670        & 3.699518 & 9.30 & 11.607 & 0.183 & 18.598 & 5.942 \\
Fe \textsc{ii} 1608        & 3.699547 & 0.53 & 12.665 & 0.042 &  3.738 & 0.445 \\
Al \textsc{ii} 1670        & 3.699547 & 0.53 & 11.518 & 0.096 &  5.378 & 0.641 \\
Si \textsc{ii} 1260,1304,1526 & 3.699558 & 0.34 & 12.891 & 0.027 & 3.996 & 0.158 \\
C \textsc{ii} 1334         & 3.699705 & 6.97 & 13.062 & 0.184 & 13.565 & 3.462 \\
C \textsc{iv} 1548, 1550   & 3.726476 & 1.36 & 13.231 & 0.033 & 14.793 & 0.722 \\
Si \textsc{iv} 1393,1402   & 3.726508 & 0.53 & 12.478 & 0.027 & 10.343 & 0.589 \\
Si \textsc{iv} 1393,1402   & 3.726808 & 1.32 & 11.725 & 0.105 &  5.682 & 1.537 \\
C \textsc{iv} 1548, 1550   & 3.726869 & 2.46 & 12.879 & 0.098 & 14.489 & 2.147 \\
Si \textsc{ii} 1260        & 3.726987 & 0.59 & 11.343 & 0.023 &  8.402 & 0.504 \\
C \textsc{ii} 1334         & 3.726988 & 0.59 & 12.386 & 0.051 & 12.848 & 0.771 \\
Si \textsc{iv} 1393,1402   & 3.726991 & 0.42 & 12.048 & 0.041 &  4.086 & 0.406 \\
Si \textsc{iv} 1393,1402   & 3.727299 & 6.44 & 12.647 & 0.035 & 57.548 & 4.059 \\
C \textsc{iv} 1548, 1550   & 3.727608 & 1.37 & 13.345 & 0.029 & 30.506 & 2.533 \\
C \textsc{iv} 1548, 1550   & 3.728196 & 0.96 & 12.774 & 0.066 & 11.458 & 1.132 \\
C \textsc{iv} 1548, 1550   & 3.767467 & 2.15 & 12.297 & 0.043 & 16.995 & 2.066 \\
Si \textsc{ii} 1260        & 3.767534 & 0.49 & 11.222 & 0.036 &  5.432 & 0.523 \\
C \textsc{ii} 1334         & 3.767534 & 0.49 & 12.102 & 0.072 &  8.306 & 0.800 \\
Si \textsc{iv} 1393,1402   & 3.767534 & 0.49 & 11.528 & 0.051 &  8.306 & 0.755 \\
C \textsc{iv} 1548, 1550   & 3.768163 & 0.32 & 13.050 & 0.009 & 13.316 & 0.311 \\
Si \textsc{iv} 1393,1402   & 3.768247 & 0.89 & 12.135 & 0.023 & 13.360 & 0.867 \\
Si \textsc{iv} 1393,1402   & 3.768594 & 0.47 & 11.843 & 0.062 &  4.041 & 0.435 \\
Si \textsc{iv} 1393,1402   & 3.768815 & 0.97 & 12.420 & 0.056 &  8.571 & 1.085 \\
C \textsc{iv} 1548, 1550   & 3.768833 & 0.68 & 13.011 & 0.015 & 18.506 & 0.829 \\
Si \textsc{iv} 1393,1402   & 3.769029 & 1.72 & 11.947 & 0.159 &  6.534 & 1.563 \\
Si \textsc{iv} 1393,1402   & 3.769263 & 1.07 & 11.904 & 0.052 &  6.976 & 0.863 \\
C \textsc{iv} 1548, 1550   & 3.769273 & 1.11 & 12.247 & 0.064 &  8.443 & 1.006 \\
C \textsc{iv} 1548, 1550   & 3.804211 & 0.73 & 13.136 & 0.010 & 27.832 & 0.704 \\
Si \textsc{iv} 1393,1402   & 3.804211 & 0.73 & 12.386 & 0.020 & 28.652 & 1.543 \\
C \textsc{iv} 1548, 1550   & 3.804610 & 1.48 & 11.693 & 0.174 &  4.526 & 1.622 \\
C \textsc{iv} 1548, 1550   & 3.805202 & 2.82 & 12.648 & 0.041 & 25.575 & 2.686 \\
C \textsc{iv} 1548, 1550   & 3.807708 & 1.53 & 12.489 & 0.028 & 18.139 & 1.390 \\

\end{longtable}

\end{appendix}

\end{document}